\documentclass[sigconf,screen,balance=false]{acmart}

\newif\ifanonymous
\makeatletter
\if@ACM@anonymous\anonymoustrue\else\anonymousfalse\fi
\makeatother

\AtBeginDocument{}

\ifPDFTeX
  \usepackage[utf8]{inputenc} % allow utf-8 input
  \usepackage[T1]{fontenc}    % use 8-bit T1 fonts
\fi % XeLaTeX uses the Unicode fonts selected by acmart.
\usepackage{xcolor}         % colors
\definecolor{linkdarkblue}{rgb}{0, 0.08, 0.45}    % used for hyperlinks
\usepackage{url}            % simple URL typesetting
\usepackage{array}          % for table
\usepackage{colortbl}       % for table
\usepackage{makecell}       % for table
\usepackage{tabularx}       % for table
\usepackage{bigstrut}       % for bigstrut
\usepackage{multirow}       % for multirow
\usepackage{colortbl}       % for cell color
\usepackage{nicefrac}       % compact symbols for 1/2, etc.
\usepackage{microtype}      % microtypography
\usepackage{graphicx}       % for figures
\usepackage[capitalise,noabbrev]{cleveref} % cleveref for \cref
\usepackage{subcaption}     % for subfigures
\usepackage{booktabs}       % for tables
\usepackage{wrapfig}        % for wrapfigure
\usepackage{placeins}       % keep experiment floats within their section
\usepackage{pifont}         % for checkmark
\usepackage{marvosym}       % for more symbols
\usepackage{algorithm}      % for algorithm
\usepackage{mathtools}      % for math
\usepackage{enumitem}       % for enumerate
\usepackage{pifont}         % for more symbols
\usepackage{algorithm}      % for algorithm
\usepackage{algorithmicx}   % for algorithm
\usepackage{algpseudocode}  % for algorithm
\usepackage{thm-restate}    % for restatable theorems
\usepackage{fontawesome5}   % bundled fonts work with both pdfLaTeX and XeLaTeX
\usepackage{comment}        % for comment content
\usepackage[normalem]{ulem} % for underline
\usepackage[most]{tcolorbox}% for colored box
\usepackage{xspace}         % for space after new command
\usepackage{amsmath,amsfonts}
\ifdefined\symbf
  \let\bm\symbf
\else
  \usepackage{bm}
\fi

\def\eqref#1{equation~\ref{#1}}
\def\1{\bm{1}}

\ifdefined\symbfsfit
\else
  \DeclareMathAlphabet{\mathsfit}{\encodingdefault}{\sfdefault}{m}{sl}
  \SetMathAlphabet{\mathsfit}{bold}{\encodingdefault}{\sfdefault}{bx}{n}
  
\fi

\allowdisplaybreaks

\newcommand{\noindentparnolinenospace}[1]{\noindent\textbf{#1} }

\newcommand{\noindentparnoline}[1]{\addvspace{0.50\baselineskip}\noindent\textbf{#1} }

\newcommand{\eqnref}[1]{(\ref{#1})}

\numberwithin{equation}{section}    % number equations within sections
\numberwithin{algorithm}{section}   % number algorithms within sections

\theoremstyle{plain}

\newtheorem*{theorem*}{Theorem}

\newtheorem*{lemma*}{Lemma}

\newtheorem*{axiom*}{Axiom}

\newtheorem*{conjecture*}{Conjecture}

\newtheorem*{assumption*}{Assumption}

\newtheorem*{proposition*}{Proposition}

\newtheorem*{corollary*}{Corollary}

\theoremstyle{definition}

\newtheorem*{definition*}{Definition}

\newtheorem*{example*}{Example}

\newtheorem*{problem*}{Problem}

\newtheorem*{question*}{Question}

\newtheorem*{exercise*}{Exercise}

\newtheorem*{remark*}{Remark}

\definecolor{darkgreen}{rgb}{0.0, 0.5, 0.0}
\definecolor{skyblue}{rgb}{0.53, 0.81, 0.98}
\definecolor{beamsearchblue}{rgb}{0.42, 0.56, 0.75}     % (108, 142, 191)
\definecolor{beamsearchyellow}{rgb}{0.84, 0.71, 0.34}   % (214, 182, 86)
\definecolor{beamsearchred}{rgb}{0.72, 0.33, 0.31}      % (184, 84, 80)
\definecolor{darkred}{rgb}{0.6, 0, 0}
\definecolor{pruning_red}{rgb}{0.64, 0.12, 0.21}        % (163, 31, 53)
\definecolor{pruning_gray}{rgb}{0.6, 0.6, 0.6}          % (153, 153, 153)
\definecolor{sensitivity_blue}{rgb}{0.30, 0.45, 0.69}   % (77, 115, 176)
\definecolor{sensitivity_orange}{rgb}{0.87, 0.52, 0.32} % (222, 133, 82)

\newcolumntype{Y}{>{\centering\arraybackslash}X}

\newcommand{\ie}{\text{i.e., }}         % that is
\newcommand{\eg}{\text{e.g., }}         % for example
\newcommand{\cf}{\text{cf. }}           % compare with or consult
\newtcolorbox{statementbox}[1][]
{
    enhanced,
    colback=blue!5!white,
    colframe=blue!60!black,
    coltitle=white,
    fonttitle=\bfseries,
    boxrule=0pt,
    bottomrule=1.5pt,
    arc=0pt,
    auto outer arc,
    left=8pt, right=8pt, top=5pt, bottom=5pt,
    toptitle=2pt, bottomtitle=2pt,
    before skip=8pt, after skip=8pt,
    breakable,
    #1
}

\definecolor{bocchipink}{HTML}{F3A6B2}
\definecolor{nijikayellow}{HTML}{F8DD74}
\definecolor{ryoblue}{HTML}{6680AE}
\definecolor{kitared}{HTML}{DD6D63}

\tcbset{
    kessokustyle/.style={
        enhanced, breakable,
        colback=#1!8!white,
        colframe=#1!90!black,
        boxrule=0pt, leftrule=3pt, arc=0pt, auto outer arc,
        left=8pt, right=8pt, top=5pt, bottom=5pt,
        before skip=8pt, after skip=8pt,
    },
}

\newcommand{\PAT}{\textsc{PAT}}
\graphicspath{{fig/}}

\copyrightyear{2026}
\acmYear{2026}
\setcopyright{cc}
\setcctype{by-nc-nd}
\acmConference[arXiv 2026] {the arXiv Preprints}{October, 2026}{Hangzhou, China.}
\acmISBN{}
\acmDOI{}
\AtBeginDocument{\fancyhead[LE,RO]{\footnotesize Preprint}}

\makeatletter
\renewcommand{\@fnsymbol}[1]{%
  \ensuremath{\ifcase#1\or \dagger\or \ddagger\or \ast\or
  \mathsection\or \mathparagraph\or \|\or **\or \dagger\dagger
  \or \ddagger\ddagger \else\@ctrerr\fi}}
\makeatother
\begin{document}

%%%%%%%%%%%%%%%%%%%%%%%%%%%%%%%%%%%%%%%%%%%%%%%%%%%%%%%%%%%%%%%%%%%%%
% TITLE -------------------------------------------------------------
\title{PAT: Popularity-Aware Tokenization for Generative Recommendation}

\settopmatter{authorsperrow=3}

\author{Yue Pan}
    \orcid{0009-0009-3726-5145}
    \affiliation{
        \institution{Zhejiang University}
        \city{Hangzhou}
        \country{China}
    }
    \email{12621230@zju.edu.cn}
\authornote{Equal contribution.}
\authornote{College of Computer Science and Technology, Zhejiang University.}

\author{Weiqin Yang}
    \orcid{0000-0002-5750-5515}
    \affiliation{
        \institution{Zhejiang University}
        \city{Hangzhou}
        \country{China}
    }
    \email{tinysnow@zju.edu.cn}
\authornotemark[1]
\authornotemark[2]

\author{Bohao Wang}
    \orcid{0009-0006-8264-3182}
    \affiliation{
        \institution{Zhejiang University}
        \city{Hangzhou}
        \country{China}
    }
    \email{bohao.wang@zju.edu.cn}
\authornotemark[2]

\author{Xinyu Wang}
    \orcid{0009-0009-4754-8114}
    \affiliation{
        \institution{Zhejiang University}
        \city{Hangzhou}
        \country{China}
    }
    \email{wangxinyu@zju.edu.cn}
\authornotemark[2]

\author{Jing Cao}
    \orcid{0000-0002-9485-4204}
    \affiliation{
        \institution{Zhejiang University}
        \city{Hangzhou}
        \country{China}
    }
    \email{cjcongjia@zju.edu.cn}

\author{Jiawei Chen}
    \orcid{0000-0002-4752-2629}
    \affiliation{
        \institution{Zhejiang University}
        \city{Hangzhou}
        \country{China}
    }
    \email{sleepyhunt@zju.edu.cn}
\authornotemark[2]
% \authornote{Corresponding author.}

\ifanonymous
    % do nothing
\else
    \renewcommand{\shortauthors}{Yue Pan et al.}
\fi

% END: TITLE -------------------------------------------------------
%%%%%%%%%%%%%%%%%%%%%%%%%%%%%%%%%%%%%%%%%%%%%%%%%%%%%%%%%%%%%%%%%%%%%

\begin{abstract}
Despite the effectiveness of generative recommendation via token-wise autoregressive generation, we find that it suffers from severe popularity bias, concentrating disproportionate exposure on popular items. Through systematic empirical analysis, we identify upstream token-level popularity bias as a key root cause: standard frequency-agnostic quantization maps popular items onto a narrow subset of semantic tokens, and the dominance of these tokens is further amplified during downstream generation.

To address this issue at its source, we propose \textbf{Popularity-Aware Tokenization (\PAT{})}, a backbone-agnostic framework that promotes higher popularity-weighted token entropy during tokenizer training. Because global token entropy over discrete assignments is non-differentiable in mini-batch training, \PAT{} introduces a differentiable surrogate regularizer that tracks historical token popularity via an exponential moving average and guides local soft assignments away from over-concentrated tokens. Jointly optimizing this regularizer with the semantic reconstruction loss encourages a more balanced popularity allocation across semantically similar tokens while preserving representation fidelity. Operating strictly during upstream tokenization, \PAT{} integrates seamlessly into existing generative recommendation backbones without altering model architectures or adding inference overhead. Extensive experiments across three public datasets and two representative backbones demonstrate the effectiveness of \PAT{} in mitigating popularity bias while improving recommendation quality.
\end{abstract}


\maketitle

% Section order follows the reference project's main/content separation.
\section{Introduction}
\label{sec:introduction}

\begin{figure*}[!t]
    \centering
    \includegraphics[width=\textwidth]{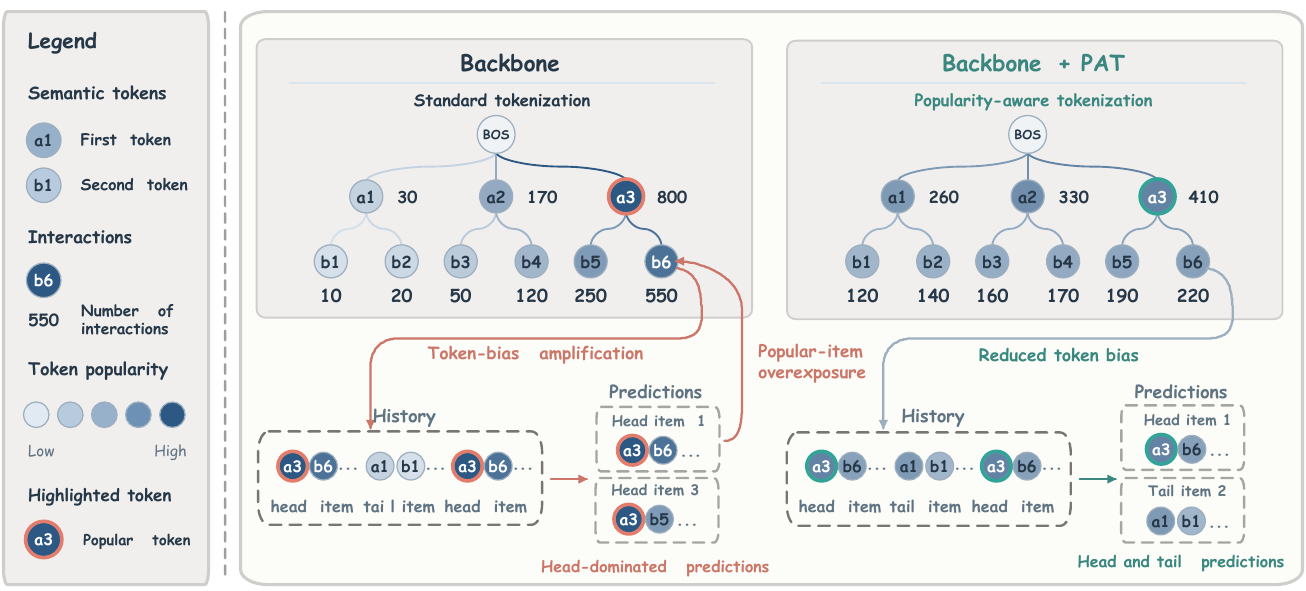}
    \caption{
    Illustration of popularity bias propagation in GR backbone and its mitigation with PAT.
    Darker nodes indicate higher token popularity. Given a history containing both head and tail items, the GR backbone exhibits biased token popularity and head-dominated predictions, whereas PAT promotes more balanced token popularity and greater tail-item exposure.
    The arrows illustrate the propagation of upstream token bias into downstream generation and the retrieval of items through their predicted semantic token sequences.
    All counts and recommendation examples are schematic.
    }
    \Description{
    Two panels compare TIGER on the left with TIGER plus PAT on the right.
    }
    \label{fig:intro}
\vspace{20pt}
\end{figure*}

Generative recommendation (GR) is attracting growing interest in both academia and industry as a new paradigm for personalized recommendation~\cite{NEURIPS2023_20dcab0f,wang2024letter,hstu2024, hou2026surveygenerativerecommendationdata, lee2026sequentialdataaugmentationgenerative, xing2026reg4recreasoningenhancedgenerativemodel, wang2024generativerecommendationnextgenerationrecommender}. A mainstream approach to GR employs a residual-quantization variational autoencoder (RQ-VAE)~\cite{zeghidour2022soundstream} to tokenize each item's semantic representation into a sequence of discrete \emph{semantic tokens}~\cite{NEURIPS2023_20dcab0f, hou2023learning, Hua_2023}. Under this hierarchical quantization, items with similar attributes share prefix tokens and thus reside within the same subtrees of a prefix tree. During inference, an autoregressive model generates the next item token by token along the prefix tree, rather than exhaustively scoring every item in a large candidate pool. By unifying semantic representation and generative retrieval, this paradigm has demonstrated promising potential and competitive performance compared to conventional sequential recommenders~\cite{kang2018sasrec,NEURIPS2023_20dcab0f,wang2024letter}.

\begin{figure*}[!t]
  \centering
  \includegraphics[width=\textwidth]{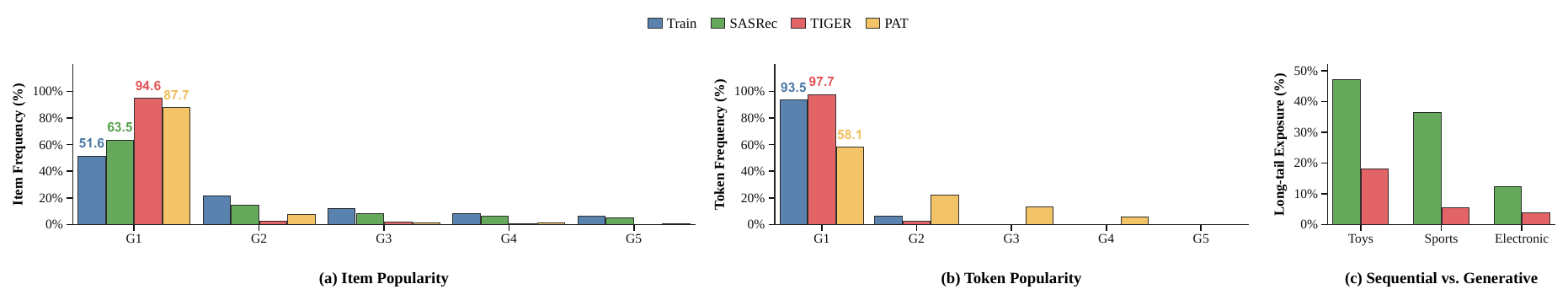}
  \caption{Popularity concentration and long-tail exposure in GR. (a) Item and (b) first-level semantic token occurrence percentages (\%) on \emph{Sports} across five equal-sized popularity groups---from G1 (top $20\%$ most popular) to G5 (least popular)---comparing training interactions with Top-5 recommendations. (c) Long-tail item exposure (\%) in Top-5 recommendations (\ie, the total percentage of tail groups G2--G5, defined as $\mathrm{Fair}\text{-}0.8@5$ in \eqnref{eq:fair-alpha}) for SASRec and TIGER across three datasets.}
  \Description{Sports pop distribution.}
  \label{fig:sports-pop-distribution}
\end{figure*}

Despite these advances, a critical challenge facing GR is its strong tendency to over-recommend popular items at the expense of long-tail ones, an issue widely known as \emph{item-level popularity bias} \cite{klimashevskaia2024survey, chen2023bias, wang2026does, wang2024distributionally, zhang2023invariant, coppolillo2024balanced}. Empirically, while all recommenders amplify training-set popularity bias during inference, GR exacerbates this bias far more severely than conventional sequential models (\eg, TIGER~\cite{NEURIPS2023_20dcab0f} vs.\ SASRec~\cite{kang2018sasrec} in \cref{fig:sports-pop-distribution}(a,c)). Such extreme bias degrades both recommendation accuracy and fairness, reinforcing the Matthew effect and filter bubbles through feedback loops between recommendation exposure and user interactions~\cite{zhu2021popularity,chen2023bias}.

To understand why GR amplifies popularity bias beyond conventional recommenders, we examine its intermediate semantic token space. We first observe that \emph{token-level popularity bias is even more extreme than item-level popularity bias}: once items are mapped into semantic tokens, a small fraction of frequent tokens dominates the vast majority of token occurrences in the encoded training interactions (\cf \cref{fig:sports-pop-distribution}(b)). Trained on such a biased token distribution, the downstream model naturally favors predicting high-frequency semantic tokens during inference. More importantly, \emph{popular items tend to be composed of these popular semantic tokens}. Because popular items often share similar characteristics and representations, the quantization process tends to group them under the same tree branches, assigning them shared, high-frequency prefix tokens. Consequently, the model's preference for generating frequent tokens and the clustering of popular items under those very tokens reinforce each other, ultimately driving the severe amplification of item-level popularity bias in GR.

To mitigate popularity bias in GR, existing studies have explored debiasing strategies at different stages, yet face fundamental limitations. A primary line of work intervenes after tokenization via item-level debiasing ~\citep{wei2021model,zhang2023model,chen2023bias,tokenweighted2026,care2026,SPRINT2026}. However, because they operate on an already biased prefix tree, penalizing popular items during training inevitably hurts long-tail items that share the same prefix tokens. Recent efforts attempt to adjust token assignments, such as splitting crowded tree nodes or reassigning popular prefixes~\citep{crab2026,yin2026echoesfilterbubblediagnosing}. However, manually rearranging discrete tree structures after quantization unavoidably overrides the learned semantic clusters, forcing semantically dissimilar items to share the same prefixes or separating similar ones, which ultimately trades off recommendation accuracy for fairness.

% Queue the distribution figure while page 2 is being set, for page 3.

To bridge this gap, we propose \textbf{Popularity-Aware Tokenization (\PAT{})}, a backbone-agnostic framework that mitigates popularity bias at the upstream semantic tokenization stage. \PAT{} introduces a popularity-weighted token entropy regularizer into the tokenizer training objective to encourage a more balanced popularity allocation across each codebook level. However, directly optimizing this entropy objective poses two key challenges: global token popularity is intractable to evaluate within a single mini-batch, and discrete nearest-neighbor token assignments are inherently non-differentiable. To enable end-to-end gradient-based optimization, we formulate a differentiable surrogate regularizer that tracks historical global token popularity via an Exponential Moving Average (EMA) and applies softmax relaxation over each item's local candidate tokens. Jointly optimizing this surrogate regularizer with the semantic reconstruction loss steers popular items away from overcrowded tokens toward under-utilized neighboring tokens, effectively alleviating token-level and downstream item-level popularity bias while preserving fine-grained semantic coherence.

By jointly optimizing semantic reconstruction and token popularity entropy end-to-end, \PAT{} offers three appealing properties: (i) \textbf{Accuracy--Fairness Synergy:} Constructing a semantically coherent yet popularity-balanced prefix tree prevents dominant prefixes from monopolizing the training gradients and beam-search decoding of the recommendation model, simultaneously enhancing long-tail item fairness and overall recommendation accuracy. (ii) \textbf{Backbone-Agnostic Integration:} Operating exclusively at the upstream tokenization stage, \PAT{} produces standard fixed-length semantic token sequences that integrate seamlessly into diverse GR architectures without modifying downstream objectives or decoding pipelines. (iii) \textbf{Negligible Computational Overhead:} \PAT{} confines debiasing to offline tokenization with minimal training cost and introduces zero additional latency to the training and online inference of the recommendation model.

To empirically evaluate the effectiveness of \PAT{}, we conduct extensive experiments across three public datasets and two mainstream GR backbones. Empirical analysis shows that \PAT{} reduces popular-token exposure from $97.71\%$ to $58.12\%$ and popular-item exposure from $94.61\%$ to $87.74\%$ on Sports (\cref{fig:sports-pop-distribution}(a,b)). Consequently, \PAT{} consistently outperforms state-of-the-art debiasing baselines, achieving average gains of 3.76\% in recommendation accuracy (NDCG and HR) and 13.03\% in long-tail fairness. Overall, these improvements effectively advance the accuracy--fairness Pareto frontier without sacrificing inference efficiency.

In summary, our contributions are as follows:
\begin{itemize}[topsep=3pt,leftmargin=10pt,itemsep=0pt]
  \item We reveal the underlying mechanism of popularity bias amplification in generative recommendation, demonstrating how upstream token-level bias in the semantic token space exacerbates downstream item-level bias.
  \item We propose \PAT{}, a principled tokenization method that mitigates token-level popularity bias via EMA-based entropy regularization with minimal computational overhead.
  \item Extensive experiments across three public benchmarks and two mainstream GR backbones demonstrate that \PAT{} consistently improves both recommendation accuracy and fairness.
\end{itemize}

\section{Preliminaries}
\label{sec:preliminaries}
In this section, we provide the necessary preliminaries for understanding our work. We formulate the task of GR in Section \ref{sec:task-formulation}, introduce the RQ-VAE in Section \ref{sec:rq-vae} and discuss the popularity bias problem in Section \ref{sec:prelim:popularity-bias}.
\subsection{Task Formulation}
\label{sec:task-formulation}
We focus on sequential recommendation~\cite{hidasi2015session,tang2018personalized,kang2018sasrec,sun2019bert4rec}, which aims to model the evolving dynamics of user preferences. Formally, let $\mathcal{U}$ and $\mathcal{I}$ denote the sets of users and items, respectively. Each user $u \in \mathcal{U}$ is associated with a chronologically ordered interaction sequence $S_u = [i_1, i_2, \ldots, i_{N-1}]$, where $i_n \in \mathcal{I}$ denotes the $n$-th interacted item. Given $S_u$, the goal is to predict the next item $i_N \in \mathcal{I}$ that user $u$ is most likely to interact with.

Recently, generative recommendation (GR)~\cite{NEURIPS2023_20dcab0f,wang2024letter} has emerged as a promising paradigm that reformulates next-item prediction as autoregressive  token sequence generation. Specifically, an upstream tokenizer maps each item $i \in \mathcal{I}$ from its content features (e.g., title and category) into a tuple of $L$ discrete semantic tokens, denoted as $\bm{s}_i = [s_i^{(1)}, s_i^{(2)}, \ldots, s_i^{(L)}]$, where $s_i^{(l)} \in \{1, \ldots, M\}$ indexes the $l$-th layer codebook of size $M$. By representing every item in $S_u$ with its semantic tokens, a sequence-to-sequence model parameterized by $\theta$ estimates the probability of the target item's token sequence  $\bm{s}_{i_N}$ as $P_\theta(\bm{s}_{i_N} \mid S_u) = \prod_{l=1}^{L} P_\theta\left(s_{i_N}^{(l)} \mid s_{i_N}^{(<l)}, S_u\right)$. The recommendation model is trained by minimizing the token-level negative log-likelihood across all user sequences:
\begin{equation}
  \mathcal{L}_{\mathrm{GR}} = -\sum_{u \in \mathcal{U}} \sum_{l=1}^{L} \log P_\theta\!\left(s_{i_N}^{(l)} \;\middle|\; s_{i_N}^{(<l)}, S_u\right).
  \label{eq:gr-loss}
\end{equation}
During inference, beam search~\cite{BEAR2026} retrieves top-scoring token sequences and maps them back to catalog items. This fine-grained formulation enables semantic sharing across items.

\subsection{RQ-VAE for GR Tokenization}
\label{sec:rq-vae}
To bridge continuous item semantics and discrete token generation, GR employs an upstream tokenizer to map each item into semantic token space. Existing works~\cite{NEURIPS2023_20dcab0f,wang2024letter} predominantly adopt the Residual-Quantized Variational Autoencoder (RQ-VAE)~\cite{zeghidour2022soundstream, Lee_2022_CVPR}, which is still the most widely used tokenizer in GR~\cite{care2026,jiang2026vstar}.

\noindentparnoline{RQ-VAE Tokenization Procedure.}
RQ-VAE quantizes each item content embedding $\mathbf{x}_i \in \mathbb{R}^D$ into $L$ discrete semantic tokens using level-specific codebooks $\mathcal{C}^{(l)} = \{\mathbf{c}_{k}^{(l)} \in \mathbb{R}^d\}_{k=1}^M$ ($l \in \{1, \ldots, L\}$). An encoder $f_\phi$ first projects $\mathbf{x}_i$ to a latent representation $\mathbf{z}_i = f_\phi(\mathbf{x}_i) \in \mathbb{R}^d$. Initializing the residual as $\mathbf{r}_i^{(0)} = \mathbf{z}_i$, each level $l$ iteratively assigns the index of the nearest codeword as token $s_{i,l}$ and updates the residual:
\begin{equation} \label{eq:rq-step}
  s_{i,l} = \arg\min_{k \in \{1, \ldots, M\}} \big\| \mathbf{r}_i^{(l-1)} - \mathbf{c}_{k}^{(l)} \big\|_2^2, \quad
  \mathbf{r}_i^{(l)} = \mathbf{r}_i^{(l-1)} - \mathbf{c}_{s_{i,l}}^{(l)}.
\end{equation}
This yields the semantic token sequence $\bm{s}_i = [s_i^{(1)}, \ldots, s_{i}^{(L)}]$ and the quantized representation $\widehat{\mathbf{z}}_i = \sum_{l=1}^L \mathbf{c}_{s_{i,l}}^{(l)}$, which a decoder $g_\psi$ maps back to $\widehat{\mathbf{x}}_i = g_\psi(\widehat{\mathbf{z}}_i)$ via the straight-through estimator~\citep{van2017}. 

RQ-VAE minimizes the reconstruction loss $\mathcal{L}_{\mathrm{recon}} = \|\mathbf{x}_i - \widehat{\mathbf{x}}_i\|_2^2$ together with the residual quantization loss $\mathcal{L}_{\mathrm{rq}}$:
\begin{equation}
  \mathcal{L}_{\mathrm{rq}} = \sum_{l=1}^L \Big( \big\| \operatorname{sg}[\mathbf{r}_i^{(l-1)}] - \mathbf{c}_{s_{i,l}}^{(l)} \big\|_2^2 + \beta \big\| \mathbf{r}_i^{(l-1)} - \operatorname{sg}[\mathbf{c}_{s_{i,l}}^{(l)}] \big\|_2^2 \Big),
\end{equation}
where $\operatorname{sg}[\cdot]$ denotes the stop-gradient operator and $\beta > 0$ is a balancing coefficient. The overall training objective is:
\begin{equation}
  \mathcal{L}_{\mathrm{RQ\text{-}VAE}} = \mathcal{L}_{\mathrm{recon}} + \mathcal{L}_{\mathrm{rq}}.
  \label{eq:rq-loss}
\end{equation}

\begin{figure*}[t]
    \centering
    \includegraphics[width=0.8\textwidth]{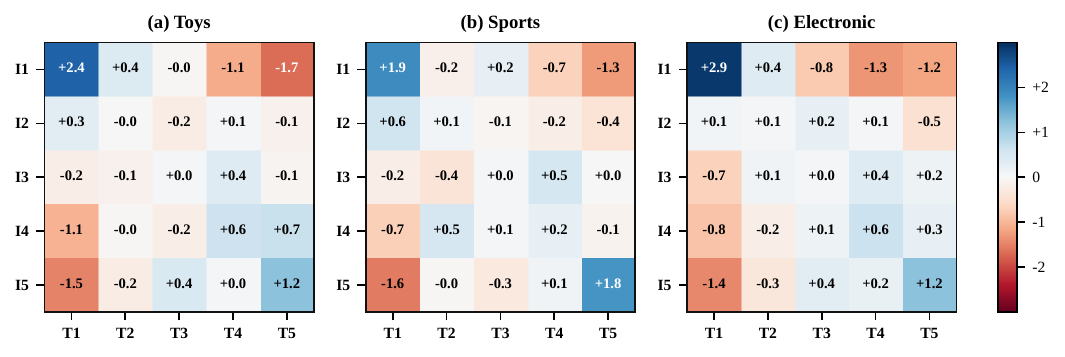}
    \caption{Item--token popularity association across \emph{Toys}, \emph{Sports}, and \emph{Electronics}. Rows group items ($I_1$--$I_5$) and columns group semantic tokens ($T_1$--$T_5$), both ranked from most to least popular. Each cell reports the difference (in percentage points) between the proportion of items in group $I_i$ assigned to token group $T_j$ and the overall assignment proportion of $T_j$ across all items, where positive values indicate over-concentration.}
    \Description{
    Three panels show the association between item popularity and semantic token popularity across three datasets.
    }
    \label{fig:item-token-association}
\end{figure*}

\subsection{Popularity Bias}
\label{sec:prelim:popularity-bias}
Recommender systems naturally exhibit a long-tail item popularity distribution, where a small fraction of popular items accounts for a disproportionately large ratio of user interactions, while the vast majority of long-tail items receive scarce interactions~\citep{chen2023bias,lin2025recommendation}. Formally, we define the training popularity of item $i \in \mathcal{I}$, denoted as $\mathrm{pop}_i$, as its total interaction frequency across all user sequences:
\begin{equation} \label{eq:item-pop}
    \mathrm{pop}_i = \sum_{u \in \mathcal{U}} \sum_{i' \in S_u} \mathbf{1}\!\left[i' = i\right],
\end{equation}
where $\mathbf{1}[\cdot]$ denotes the indicator function. For instance, on the \emph{Sports} benchmark, the top-$20\%$ most popular items (ranked by $\mathrm{pop}_i$) occupy $51.57\%$ of all training interactions, whereas the remaining $80\%$ long-tail items share $48.43\%$ (\cf \cref{fig:sports-pop-distribution}(a)). Training on such skewed interaction data gives rise to \emph{item-level popularity bias}: recommendation models not only inherit the skewness of the training distribution, but severely amplify it during inference by over-recommending popular items at the expense of long-tail ones. Beyond hurting recommendation accuracy and long-tail item discoverability, this bias reinforces itself through user--system feedback loops, exacerbating the Matthew effect and narrowing user interests into filter bubbles~\citep{zhu2021popularity,klimashevskaia2024survey}.

To quantify the severity of item-level popularity bias, we follow prior work~\citep{lin2025recommendation,SPRINT2026} and adopt $\mathrm{Fair}\text{-}\alpha@K$, which measures the exposure ratio of bottom-$\alpha$ long-tail items in the Top-$K$ recommendations. Specifically, let $\mathcal{I}_{\mathrm{tail}}^\alpha \subset \mathcal{I}$ denote the bottom-$\alpha$ fraction of items with the lowest $\mathrm{pop}_i$. Given the Top-$K$ recommendation list $\mathcal{R}_u^K$ generated for user $u \in \mathcal{U}$, $\mathrm{Fair}\text{-}\alpha@K$ is defined as:
\begin{equation} \label{eq:fair-alpha}
    \mathrm{Fair}\text{-}\alpha@K
    =
    \frac{1}{|\mathcal{U}|K}
    \sum_{u\in\mathcal{U}}
    \sum_{i\in\mathcal{R}_u^K}
    \mathbf{1}\!\left[i\in\mathcal{I}_{\mathrm{tail}}^\alpha\right],
\end{equation}
where a higher value indicates higher long-tail item exposure. Following standard practice~\citep{lin2025recommendation,SPRINT2026}, we set $\alpha = 0.8$ across all datasets to designate the bottom $80\%$ of items as long-tail items.

\section{Rethinking Popularity Bias in GR}
\label{sec:rethinking-popularity-bias}
While item-level popularity bias is a notorious issue across recommendation paradigms, our empirical investigation reveals that \emph{GR amplifies this bias far more severely than conventional sequential models}. As illustrated in \cref{fig:sports-pop-distribution}(a), although the conventional recommender~\citep{kang2018sasrec} already amplifies the exposure of the top-$20\%$ popular items from $51.6\%$ in the training set to $63.5\%$ during inference, the representative generative recommender TIGER~\citep{NEURIPS2023_20dcab0f} pushes this concentration to an extreme $94.6\%$, leaving the bottom-$80\%$ long-tail items almost completely unexposed. This disparity holds consistently across datasets (\cref{fig:sports-pop-distribution}(c)).

To understand why GR so severely exacerbates item-level popularity bias, we trace its root cause to the discrete token space and uncover its amplification mechanism bridging upstream tokenization and downstream generation: (i) \emph{semantic tokens exhibit severe token-level popularity bias that is amplified during autoregressive decoding}, and (ii) \emph{popular items disproportionately concentrate on high-frequency semantic tokens during quantization}.

\noindentparnolinenospace{Token-Level Popularity Bias and Autoregressive Amplification.}
Since GR represents each item via its semantic token sequence, all training interactions of items sharing the same semantic token accumulate onto that token. Formally, we define the training popularity of semantic token $k \in \{1, \dots, M\}$ at codebook level $l$ as the cumulative training interactions of all items assigned to it~\citep{crab2026}:
\begin{equation} \label{eq:token-popularity-mass}
    \mathrm{pop}_{l,k} = \sum_{i\in\mathcal{I}} \mathrm{pop}_i \cdot \mathbf{1}\!\left[s_i^{(l)} = k\right].
\end{equation}
Rather than merely counting how many distinct items map to token $k$, $\mathrm{pop}_{l,k}$ captures the actual interaction frequency with which the recommendation model observes token $k$ during training. Because standard tokenizers (\eg, RQ-VAE) optimize semantic reconstruction without regard to item interaction frequency, $\mathrm{pop}_{l,k}$ becomes highly skewed across the codebook. As shown in \cref{fig:sports-pop-distribution}(b), the top-$20\%$ most popular semantic tokens in the first codebook already absorb $93.50\%$ of training token occurrences on \emph{Sports}, far exceeding the ideal $20\%$ uniform share.

Trained on such biased token sequences under the next-token prediction objective (\eqnref{eq:gr-loss}), the recommendation model favors high-frequency semantic tokens~\citep{lin2025recommendation} in the final sequence representations. During multi-step beam search decoding, this preference compounds across prefix levels, steering generation trajectories overwhelmingly toward dominant token branches. Empirically, \cref{fig:sports-pop-distribution}(b) demonstrates that GR model amplifies the exposure share of these top-$20\%$ popular tokens to an extreme $97.7\%$ during inference—an increase of $4.2$ percentage points over training—effectively starving the remaining $80\%$ of the codebook.

\noindentparnoline{Popular Items Concentrate on Popular Semantic Tokens.} To explore how token-level popularity bias translates into item-level popularity bias, we empirically verify that popular items disproportionately map to high-frequency semantic tokens during quantization. Directly measuring this association is prone to self-inclusion bias: because $\mathrm{pop}_{l,k}$ in \eqnref{eq:token-popularity-mass} sums $\mathrm{pop}_i$, a highly popular item's own interactions will mechanically inflate the popularity of its assigned tokens even if all other co-assigned items are unpopular. To eliminate this confounding effect, we employ five-fold cross-fitting over the item set $\mathcal{I}$: for each held-out fold of items, we compute out-of-fold token popularity at each codebook level using only items from the remaining four folds. Based on $\mathrm{pop}_i$ and out-of-fold $\mathrm{pop}_{l,k}$, we partition items and per-level semantic tokens into five equal-sized popularity quintiles ($I_1$--$I_5$ and $T_1$--$T_5$, from most to least popular). Treating each item's token assignment equally (without weighting by $\mathrm{pop}_i$) and pooling across all $L$ codebook levels, we measure the empirical proportion of token assignments from item group $I_i$ that fall into token group $T_j$, denoted as $P(T_j \mid I_i)$, and report its deviation from the marginal proportion $P(T_j)$ across all items, \ie, $P(T_j \mid I_i) - P(T_j)$.

As shown in \cref{fig:item-token-association}, all three datasets exhibit a clear diagonal pattern with strong positive deviations in the upper-left and lower-right corners: \emph{popular items ($I_1$) disproportionately map to the most popular semantic tokens ($T_1$), whereas long-tail items ($I_5$) are relegated to the least popular semantic tokens ($T_5$)}. Taken together, these findings clarify the complete amplification chain of popularity bias in GR: upstream tokenization concentrates training interactions onto a few high-frequency semantic tokens, the recommendation model further over-generates these tokens during decoding, and because popular items cluster within them, the excess exposure ultimately flows to popular items.

\section{Methodology}
\label{sec:method}
To overcome the bias amplification mechanism identified in \cref{sec:rethinking-popularity-bias}, we propose \emph{Popularity-Aware Tokenization} (\PAT{}), a novel upstream popularity-entropy regularized tokenization framework. By balancing token popularity during RQ-VAE training, \PAT{} prevents downstream training from being dominated by high-frequency tokens, enabling the model to capture genuine collaborative signals and ultimately mitigating item-level popularity bias.
Below, we detail the formulation of \PAT{} (\cref{sec:pat}), analyze its debiasing mechanism and key advantages, and discuss why it overcomes the fundamental limitations of existing paradigms (\cref{sec:limitations}).

\subsection{Popularity-Aware Tokenization (\PAT{})}
\label{sec:pat}
\noindentparnolinenospace{Ideal Popularity-Balancing Regularizer.}
Since upstream bias arises when a few semantic tokens absorb the vast majority of training interactions, the ideal remedy is to distribute historical interactions evenly across all $M$ semantic tokens at each codebook level $l \in \{1, \ldots, L\}$. Let $\overline{\mathrm{pop}}_i$ denote the mean-normalized training popularity of item $i$. To align each level's normalized semantic token popularity distribution $p_l = (p_{l,1}, \ldots, p_{l,M})$ ($p_{l,k} \propto \mathrm{pop}_{l,k}$ in \eqnref{eq:token-popularity-mass}) with the uniform distribution $u_l = (1/M, \ldots, 1/M)$, we formulate the ideal popularity-balancing regularizer $\mathcal{L}_{\mathrm{pop}}$ as the average KL divergence across all $L$ levels:
\begin{equation} \label{eq:pat-ideal-objective}
    \mathcal{L}_{\mathrm{pop}} = \frac{1}{L}\sum_{l=1}^L D_{\mathrm{KL}}\!\left(p_l \,\|\, u_l\right) = \frac{1}{L}\sum_{l=1}^L \sum_{k=1}^M p_{l,k} \log \frac{p_{l,k}}{1/M},
\end{equation}
where $p_{l,k} = \frac{1}{|\mathcal{I}|}\sum_{i\in\mathcal{I}} \overline{\mathrm{pop}}_i \cdot \mathbf{1}\big[s_i^{(l)} = k\big]$. Since $D_{\mathrm{KL}}(p_l \,\|\, u_l) = \log M - \mathcal{H}(p_l)$, minimizing $\mathcal{L}_{\mathrm{pop}}$ is equivalent to maximizing the popularity-weighted token entropy $\mathcal{H}(p_l) = -\sum_{k=1}^{M} p_{l,k} \log p_{l,k}$. However, directly optimizing \eqnref{eq:pat-ideal-objective} via mini-batch gradient descent is intractable due to two fundamental challenges: 
\begin{itemize}[topsep=3pt,leftmargin=10pt,itemsep=0pt]
  \item \emph{Estimation intractability}: computing the exact $p_{l,k}$ requires scanning the entire item corpus at every training step. 
  \item \emph{Non-differentiability}: the hard token assignment $\mathbf{1}[s_i^{(l)} = k]$ in the definition of $p_{l,k}$ has zero gradients almost everywhere, precluding end-to-end backpropagation.
\end{itemize}
To overcome these challenges, \PAT{} approximates $\mathcal{L}_{\mathrm{pop}}$ with a tractable surrogate $\hat{\mathcal{L}}_{\mathrm{pop}}$ by combining \emph{token-level EMA popularity estimation} with \emph{differentiable entropy regularization}

\noindentparnoline{Token-Level Popularity Estimation via EMA.}
To track the evolving global semantic token popularity distribution $p_l$ under mini-batch training without full-corpus scans, we maintain an Exponential Moving Average (EMA) estimator~\citep{moralesbrotons2024exponentialma} $E_{l,k}^{(t)}$, initialized uniformly as $E_{l,k}^{(0)} = 1/M$. Given an item mini-batch $B_t \subset \mathcal{I}$ at training step $t$, we compute the batch-level popularity mass $\hat{E}_{l,k}^{(B_t)}$ and update $E_{l,k}^{(t+1)}$ via EMA:
\begin{equation} \label{eq:pat-ema}
\begin{aligned}
    \hat{E}_{l,k}^{(B_t)} &= \frac{1}{|B_t|} \sum_{i\in B_t} \overline{\mathrm{pop}}_i \, \mathbf{1}\big[s_i^{(l)} = k\big], \\
    E_{l,k}^{(t+1)} &= \rho_t E_{l,k}^{(t)} + (1 - \rho_t) \hat{E}_{l,k}^{(B_t)},
\end{aligned}
\end{equation}
where the decay rate follows a corpus half-life schedule $\rho_t = 2^{-|B_t|/H}$ with $H = |\mathcal{I}|$, and $\bm{E}_l^{(t)}$ is $\ell_1$-normalized upon readout for loss computation to ensure $\sum_{k=1}^M E_{l,k}^{(t)} = 1$. Under slowly evolving parameters within the effective half-life window, this EMA tracker serves as a \emph{quasi-stationary, asymptotically unbiased, and low-variance estimator} of $p_{l,k}$ at negligible cost. Formal proof is provided in \cref{lemma:pat-weighted-ema}.

\noindentparnoline{Differentiable Token Entropy Regularization.}
To maximize the popularity-weighted token entropy $\mathcal{H}(p_l)$ end-to-end without distorting item semantics, we replace the non-differentiable indicator $\mathbf{1}[s_i^{(l)} = k]$ with a soft assignment distribution over each item's local semantic candidates. Let $d_{i,l,k} = \|\mathbf{r}_i^{(l-1)} - \mathbf{c}_{k}^{(l)}\|_2^2$ denote the squared Euclidean distance to $\mathbf{c}_{k}^{(l)}$ (\cf \eqnref{eq:rq-step}), and let $\mathcal{N}_{i,l} \subset \{1, \ldots, M\}$ index its $K_c$ nearest candidate tokens ($K_c \ll M$). We define the soft assignment probability $q_{i,l,k}$ over $\mathcal{N}_{i,l}$ as:
\begin{equation} \label{eq:pat-soft-assignment}
    q_{i,l,k} = \frac{\exp\!\left[-d_{i,l,k} / (s_l \tau)\right]}{\sum_{j\in\mathcal{N}_{i,l}} \exp\!\left[-d_{i,l,j} / (s_l \tau)\right]}, \quad k \in \mathcal{N}_{i,l},
\end{equation}
and $q_{i,l,k} = 0$ for $k \notin \mathcal{N}_{i,l}$, where $\tau > 0$ is a temperature hyperparameter and $s_l$ normalizes distances at level $l$. Since the nearest token $s_i^{(l)} = \arg\min_k d_{i,l,k}$ always resides in $\mathcal{N}_{i,l}$, $q_{i,l,k}$ converges exactly to $\mathbf{1}[s_i^{(l)} = k]$ as $\tau \to 0^+$. Combining $q_{i,l,k}$ with the stop-gradient EMA estimate $\operatorname{sg}[E_{l,k}^{(t)}]$ to form the log-popularity penalty $b_{l,k}^{(t)} = \log(\operatorname{sg}[E_{l,k}^{(t)}] / \frac{1}{M})$, we obtain our differentiable entropy regularizer $\hat{\mathcal{L}}_{\mathrm{pop}}$ for \eqnref{eq:pat-ideal-objective}:
\begin{equation} \label{eq:pat-item-loss}
    \hat{\mathcal{L}}_{\mathrm{pop}} = \frac{1}{L|B_t|} \sum_{l=1}^{L} \sum_{i\in B_t} \overline{\mathrm{pop}}_i \sum_{k\in\mathcal{N}_{i,l}} q_{i,l,k} \underbrace{\log \frac{\operatorname{sg}\!\big[E_{l,k}^{(t)}\big]}{1/M}}_{b_{l,k}^{(t)}}.
\end{equation}
Minimizing $\hat{\mathcal{L}}_{\mathrm{pop}}$ maximizes the popularity-weighted token entropy by steering popular items away from congested tokens ($E_{l,k}^{(t)} > 1/M$) toward under-utilized candidates within $\mathcal{N}_{i,l}$. Note that detaching $E_{l,k}^{(t)}$ inside $b_{l,k}^{(t)}$ does not lose gradient information: since $\sum_{k=1}^M p_{l,k} = 1$, the gradient through the logarithmic term vanishes identically ($\sum_{k=1}^M p_{l,k}\nabla \log p_{l,k} = \sum_{k=1}^M \nabla p_{l,k} = \nabla 1 = 0$), so differentiating solely through $q_{i,l,k}$ preserves the exact first-order entropy gradient of \eqnref{eq:pat-ideal-objective}. Moreover, detaching noisy mini-batch fluctuations inside the logarithm suppresses gradient variance and prevents unstable spikes from rare tokens ($E_{l,k}^{(t)} \to 0$).

\noindentparnoline{Joint Training Objective.}
Finally, we integrate the popularity-balancing surrogate $\hat{\mathcal{L}}_{\mathrm{pop}}$ into the base tokenizer training objective $\mathcal{L}_{\mathrm{base}}$ (\eg $\mathcal{L}_{\mathrm{RQ\text{-}VAE}}$ in \eqnref{eq:rq-loss}):
\begin{equation} \label{eq:pat-objective}
    \mathcal{L}_{\mathrm{tokenizer}} = \mathcal{L}_{\mathrm{base}} + \lambda \hat{\mathcal{L}}_{\mathrm{pop}},
\end{equation}
where $\lambda > 0$ controls the regularization strength. By jointly optimizing semantic reconstruction with neighborhood-constrained popularity balancing, \PAT{} not only preserves fine-grained item semantics within local neighborhoods, but also prevents popular items from collapsing into a few dominant tokens (\cf \cref{fig:sports-pop-distribution}). These effects collectively break the upstream-to-downstream bias amplification loop and reduce the risk of pruning relevant long-tail items during beam search, enhancing both recommendation accuracy and exposure fairness (\cf \cref{table:main}).

\noindentparnoline{Why \PAT{} Works.}
From a gradient perspective, the popularity-weighted penalty $\overline{\mathrm{pop}}_i b_{l,k}^{(t)}$ in \eqnref{eq:pat-item-loss} increases monotonically with the tracked token popularity $E_{l,k}^{(t)}$ and scales with item popularity $\overline{\mathrm{pop}}_i$. When multiple popular items (large $\overline{\mathrm{pop}}_i$) map to the same semantic token $k$, $E_{l,k}^{(t)}$ rises above the uniform target $1/M$ ($b_{l,k}^{(t)} > 0$) and induces a strong repulsive gradient on $q_{i,l,k}$, redistributing their soft assignments toward under-utilized candidates ($b_{l,k}^{(t)} < 0$) within the local neighborhood $\mathcal{N}_{i,l}$. Maximizing the popularity-weighted token entropy $\mathcal{H}(p_l)$ in this manner prevents popular items from clustering into dominant semantic tokens and equalizes token popularity mass $\mathrm{pop}_{l,k}$ across each codebook level.

Consequently, when user interaction histories are converted into semantic token sequences, the recommendation model is trained on a substantially more balanced token distribution. Preventing training gradients from being dominated by a few high-frequency tokens enables the recommendation model to capture finer-grained collaborative signals and curbs popular-branch dominance during beam search. Empirically, as shown in \cref{fig:sports-pop-distribution}(a)--(b) on \emph{Sports}, \PAT{} reduces the inference exposure proportion of the top-$20\%$ semantic tokens from $97.7\%$ in TIGER to $58.1\%$, which in turn lowers that of the top-$20\%$ popular items from $94.6\%$ to $87.7\%$.

\subsection{Analyses and Discussion}
\label{sec:pat-analysis}
\noindentparnolinenospace{Advantages of \PAT{}.}
Echoing our design principles, \PAT{} offers three compelling properties for practical deployment:
\begin{itemize}[topsep=3pt,leftmargin=10pt,itemsep=1pt]
    \item \textbf{Semantic Alignment for Accuracy--Fairness Synergy:} \PAT{} jointly optimizes semantic reconstruction and token popularity entropy end-to-end while restricting redistribution to each item's Top-$K_c$ nearest candidate tokens $\mathcal{N}_{i,l}$. This preserves intra-branch semantic coherence while relieving codebook crowding, preventing the recommendation model from collapsing onto a few dominant prefixes and achieving simultaneous gains in accuracy and fairness.
    \item \textbf{Backbone-Agnostic Integration:} Because \PAT{} operates exclusively during the upstream tokenization stage (\eqnref{eq:pat-objective}), it requires zero modifications to the recommendation model architecture, training objective, or beam-search decoding pipeline, allowing seamless integration into diverse GR backbones.
    \item \textbf{Unbiased Estimation with Negligible Overhead:} While the EMA tracker guarantees an asymptotically unbiased estimate of global token popularity (\cref{lemma:pat-weighted-ema}), \PAT{} reuses the precomputed quantization distances $d_{i,l,k}$ from RQ-VAE. Consequently, it incurs only $O(L|B_t|M)$ additional complexity per mini-batch, where $L$ is the number of quantization levels, $|B_t|$ is the mini-batch size, and $M$ is the codebook size per level. This is negligible compared to the $O(L|B_t|Md)$ distance computation in standard RQ-VAE (with latent dimension $d$), adding only about ${\sim}3\%$ to upstream tokenizer training time (\cref{fig:runtime-comparison}) and zero overhead during downstream training and inference.
\end{itemize}

\noindentparnoline{Comparison with Existing Paradigms}
\label{sec:limitations}
Our findings in \cref{sec:rethinking-popularity-bias} reveal that popularity bias in GR originates from upstream tokenization and is subsequently compounded by autoregressive sequence modeling. This explains why existing paradigms fail to optimize the upstream tokenizer end-to-end. Below, we contrast \PAT{} against two prevailing paradigms: 
\begin{itemize}[topsep=3pt,leftmargin=10pt,itemsep=1pt]
    \item \textbf{Downstream Debiasing:} Conventional debiasing methods typically intervene during downstream training via item-level loss reweighting or regularization~\citep{wei2021model,zhang2023mitigating,chen2023bias,lin2025recommendation,SPRINT2026}. While effective when items are treated as independent atomic IDs, these methods overlook the compositional nature of GR, where multiple items share semantic tokens. Consequently, penalizing a popular item during model training inevitably suppresses its constituent semantic tokens, inflicting collateral damage on long-tail items that share the same tokens. Even recent downstream adaptations for GR---such as adjusting token-level training losses~\citep{tokenweighted2026} or reranking generated candidates~\citep{care2026}---leave the upstream biased token assignments intact. As long as popular and niche items remain entangled in the same tokens, or niche tokens are pruned early during step-by-step beam search, downstream interventions alone cannot fundamentally resolve the bias.
    \item \textbf{Heuristic Upstream Tokenizer Modifications:} Recent studies attempt token-level debiasing at the upstream tokenization stage via post-hoc tree restructuring or head-to-tail prefix inheritance~\citep{crab2026,yin2026echoesfilterbubblediagnosing}, but rely on handcrafted rules that struggle to reconcile semantic quantization quality with token popularity balance. For example, CRAB~\citep{crab2026} splits popular parent tokens based on interaction counts and redistributes their child nodes; however, its heuristic layer selection and splitting ratios require manual tuning and disrupt learned codebook semantics, often degrading recommendation accuracy. GHOST~\citep{yin2026echoesfilterbubblediagnosing} represents each tail item by inheriting the semantic token prefix of its semantically nearest head item. However, interaction frequencies vary widely even among head items, so heuristic head-to-tail grouping fails to equalize token popularity across the codebook; if a tail item inherits a relatively low-frequency head prefix, its generation remains bottlenecked by that prefix probability.  Furthermore, GHOST assigns different token sequence lengths to head and tail items, requiring variable-length sequence parsing and early-stopping branching that add design complexity and computational overhead. In contrast, \PAT{} jointly optimizes semantic reconstruction and token popularity balance end-to-end while preserving a uniform sequence length $L$.
\end{itemize}

\setlength{\intextsep}{2pt}
\begin{table}[H]
    \centering
    \small
    \captionsetup{skip=2pt}
    \caption{Dataset statistics.}
    \label{tab:dataset-statistics}
    \begin{tabular}{l|cccc}
    \toprule
    \textbf{Dataset}
        & \textbf{\#Users}
        & \textbf{\#Items}
        & \textbf{\#Interactions}
        & \textbf{Density} \\
    \midrule
    \textbf{Toys}
        & 19,124
        & 11,758
        & 165,247
        & 0.0735\% \\
    \textbf{Sports}
        & 35,265
        & 18,173
        & 293,400
        & 0.0458\% \\
    \textbf{Electronic}
        & 183,699
        & 61,028
        & 1,608,404
        & 0.0143\% \\
    \bottomrule
    \end{tabular}
\end{table}
\begin{table*}[!t]
% TABLE: MAIN RESULTS (@5 AND @10) ----------------------------------
% Generated by scripts/generate_main_table.py from main_table.xlsx (sheet: main).
% Rank and improvement calculations use unrounded scores; SASRec and HSTU are reference-only.
% Requires graphicx, booktabs, multirow, ulem[normalem], xcolor, and darkred.
% The enclosing float is defined in experiments.tex.
  \centering
  \caption{
    Overall performance comparison on TIGER and LETTER at $K\in\{5,10\}$.
    N@$K$, H@$K$, and F@$K$ denote NDCG@$K$, HitRatio@$K$, and Fair-0.8@$K$, respectively; higher is better for all metrics.
    SASRec and HSTU are included as sequential recommendation references.
    Within each block, the best results are highlighted in bold, and the best baselines are underlined.
    \textcolor{darkred}{\textbf{Imp.\%}} reports PAT's relative improvement over the best baseline.
  }
  \label{table:main}
  \setlength{\tabcolsep}{3pt}
  \resizebox{\textwidth}{!}{
    \begin{tabular}{l|cccccc|cccccc|cccccc}
    \toprule
    \multicolumn{1}{c|}{\multirow{2}{*}{\textbf{Methods}}} & \multicolumn{6}{c|}{\textbf{Sports}} & \multicolumn{6}{c|}{\textbf{Toys}} & \multicolumn{6}{c}{\textbf{Electronic}} \\
    \cmidrule(lr){2-7} \cmidrule(lr){8-13} \cmidrule(lr){14-19}
    & \textbf{N@5} & \textbf{N@10} & \textbf{H@5} & \textbf{H@10} & \textbf{F@5} & \textbf{F@10} & \textbf{N@5} & \textbf{N@10} & \textbf{H@5} & \textbf{H@10} & \textbf{F@5} & \textbf{F@10} & \textbf{N@5} & \textbf{N@10} & \textbf{H@5} & \textbf{H@10} & \textbf{F@5} & \textbf{F@10} \\
    \midrule
    \textbf{SASRec} & .0117 & .0162 & .0227 & .0367 & .3653 & .3225 & .0163 & .0207 & .0312 & .0447 & .4720 & .4262 & .0098 & .0141 & .0189 & .0323 & .1244 & .0851 \\
    \textbf{HSTU} & .0138 & .0179 & .0249 & .0377 & .3082 & .2999 & .0198 & .0263 & .0374 & .0577 & .4146 & .3810 & .0117 & .0158 & .0206 & .0335 & .0093 & .0068 \\
    \midrule
    \textbf{TIGER} & .0141 & .0175 & .0217 & .0320 & .0539 & .0914 & .0229 & .0295 & .0346 & .0552 & .1819 & .2263 & .0190 & .0225 & .0281 & .0387 & .0382 & .0716 \\
    +CRAB & .0115 & .0144 & .0180 & .0268 & .0149 & .0548 & .0211 & .0272 & .0330 & .0522 & .1425 & .1995 & .0137 & .0165 & .0205 & .0292 & .0068 & .0305 \\
    +CARE & .0149 & .0180 & .0227 & .0322 & .0646 & .1043 & .0241 & .0294 & .0364 & .0528 & .2155 & .2509 & .0168 & .0201 & .0248 & .0348 & .0455 & .0779 \\
    +GHOST & .0151 & .0190 & .0233 & .0352 & .0609 & .1311 & .0217 & .0273 & .0345 & .0518 & .2080 & .2813 & \uline{.0207} & \uline{.0243} & \uline{.0299} & .0409 & \uline{.0607} & .0875 \\
    +TWMTL & \uline{.0158} & \uline{.0195} & \uline{.0243} & \uline{.0359} & .0953 & .1354 & .0242 & .0303 & .0373 & .0562 & .2018 & .2422 & .0201 & .0237 & .0293 & .0404 & .0439 & .0808 \\
    +ReSN & .0154 & .0194 & .0235 & .0357 & .0961 & .1457 & .0245 & .0310 & .0374 & \uline{.0577} & .2201 & .2620 & .0196 & .0232 & .0286 & .0396 & .0598 & \uline{.1004} \\
    +SPRINT & .0155 & .0191 & .0237 & .0349 & \uline{.0986} & \uline{.1480} & \uline{.0251} & \uline{.0313} & \uline{.0376} & .0566 & \uline{.2556} & .2878 & .0205 & .0242 & .0297 & \uline{.0410} & .0579 & .0958 \\
    +LogDet & .0150 & .0191 & .0225 & .0351 & .0937 & .1459 & .0250 & .0309 & .0375 & .0558 & .2436 & \uline{.2912} & .0202 & .0238 & .0295 & .0405 & .0598 & .0990 \\
    \cmidrule(lr){1-1} \cmidrule(lr){2-7} \cmidrule(lr){8-13} \cmidrule(lr){14-19}
    \textbf{+PAT} & \textbf{.0164} & \textbf{.0202} & \textbf{.0253} & \textbf{.0368} & \textbf{.1226} & \textbf{.1896} & \textbf{.0262} & \textbf{.0321} & \textbf{.0394} & \textbf{.0578} & \textbf{.2599} & \textbf{.3015} & \textbf{.0213} & \textbf{.0248} & \textbf{.0307} & \textbf{.0418} & \textbf{.0754} & \textbf{.1128} \\
    \textcolor{darkred}{\textbf{Imp.\%}} & \textcolor{darkred}{\textbf{+4.25\%}} & \textcolor{darkred}{\textbf{+3.37\%}} & \textcolor{darkred}{\textbf{+4.08\%}} & \textcolor{darkred}{\textbf{+2.69\%}} & \textcolor{darkred}{\textbf{+24.35\%}} & \textcolor{darkred}{\textbf{+28.09\%}} & \textcolor{darkred}{\textbf{+4.27\%}} & \textcolor{darkred}{\textbf{+2.54\%}} & \textcolor{darkred}{\textbf{+4.87\%}} & \textcolor{darkred}{\textbf{+0.18\%}} & \textcolor{darkred}{\textbf{+1.69\%}} & \textcolor{darkred}{\textbf{+3.54\%}} & \textcolor{darkred}{\textbf{+2.66\%}} & \textcolor{darkred}{\textbf{+2.30\%}} & \textcolor{darkred}{\textbf{+2.75\%}} & \textcolor{darkred}{\textbf{+1.87\%}} & \textcolor{darkred}{\textbf{+24.25\%}} & \textcolor{darkred}{\textbf{+12.33\%}} \\
    \midrule
    \textbf{LETTER} & .0161 & .0203 & .0247 & .0377 & .0633 & .0943 & .0252 & .0319 & .0386 & .0592 & .1862 & .2310 & .0194 & .0237 & .0290 & .0421 & .0272 & .0675 \\
    +CRAB & .0132 & .0169 & .0205 & .0319 & .0258 & .0601 & .0200 & .0267 & .0325 & .0535 & .1534 & .2157 & .0184 & .0215 & .0266 & .0365 & .0193 & .0617 \\
    +CARE & .0151 & .0194 & .0236 & .0368 & .0840 & .1112 & .0244 & .0307 & .0371 & .0565 & .2413 & .2799 & .0180 & .0219 & .0271 & .0391 & .0282 & .0610 \\
    +GHOST & .0161 & .0203 & .0246 & .0375 & .0824 & .1254 & .0231 & .0290 & .0354 & .0539 & .2129 & .2860 & .0191 & .0223 & .0276 & .0375 & .0339 & .0750 \\
    +TWMTL & .0166 & .0211 & .0252 & .0392 & .0850 & .1140 & \uline{.0266} & \uline{.0335} & \uline{.0405} & \uline{.0620} & .1938 & .2297 & .0205 & .0247 & .0306 & .0437 & .0265 & .0602 \\
    +ReSN & .0166 & .0211 & .0250 & .0391 & .0883 & .1194 & .0261 & .0326 & .0390 & .0591 & .2388 & .2860 & .0209 & .0250 & .0308 & .0435 & .0494 & .0945 \\
    +SPRINT & \uline{.0169} & \uline{.0211} & \uline{.0261} & .0392 & .0985 & .1318 & .0259 & .0326 & .0390 & .0596 & .2356 & .2758 & \uline{.0211} & \uline{.0252} & \uline{.0309} & .0435 & .0404 & .0782 \\
    +LogDet & .0164 & .0209 & .0255 & \uline{.0396} & \uline{.1058} & \uline{.1393} & .0262 & .0329 & .0397 & .0605 & \uline{.2567} & \uline{.3012} & .0209 & .0250 & .0308 & \uline{.0437} & \uline{.0534} & \uline{.0972} \\
    \cmidrule(lr){1-1} \cmidrule(lr){2-7} \cmidrule(lr){8-13} \cmidrule(lr){14-19}
    \textbf{+PAT} & \textbf{.0183} & \textbf{.0227} & \textbf{.0283} & \textbf{.0420} & \textbf{.1211} & \textbf{.1531} & \textbf{.0271} & \textbf{.0344} & \textbf{.0413} & \textbf{.0637} & \textbf{.2986} & \textbf{.3452} & \textbf{.0220} & \textbf{.0262} & \textbf{.0320} & \textbf{.0449} & \textbf{.0557} & \textbf{.0998} \\
    \textcolor{darkred}{\textbf{Imp.\%}} & \textcolor{darkred}{\textbf{+8.31\%}} & \textcolor{darkred}{\textbf{+7.56\%}} & \textcolor{darkred}{\textbf{+8.48\%}} & \textcolor{darkred}{\textbf{+5.94\%}} & \textcolor{darkred}{\textbf{+14.44\%}} & \textcolor{darkred}{\textbf{+9.88\%}} & \textcolor{darkred}{\textbf{+2.13\%}} & \textcolor{darkred}{\textbf{+2.68\%}} & \textcolor{darkred}{\textbf{+1.81\%}} & \textcolor{darkred}{\textbf{+2.87\%}} & \textcolor{darkred}{\textbf{+16.31\%}} & \textcolor{darkred}{\textbf{+14.59\%}} & \textcolor{darkred}{\textbf{+4.29\%}} & \textcolor{darkred}{\textbf{+3.83\%}} & \textcolor{darkred}{\textbf{+3.75\%}} & \textcolor{darkred}{\textbf{+2.83\%}} & \textcolor{darkred}{\textbf{+4.22\%}} & \textcolor{darkred}{\textbf{+2.66\%}} \\
    \bottomrule
    \end{tabular}
  }
% END: TABLE: MAIN RESULTS -----------------------------------------

\par
\begingroup
\captionsetup{type=figure,skip=1pt}
  \centering
  \includegraphics[width=0.95\textwidth]{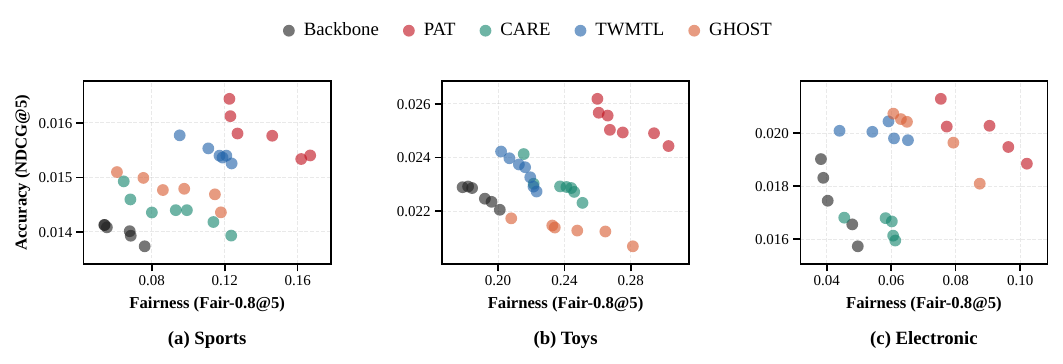}
  \caption{Pareto frontier of accuracy (NDCG@5) and fairness (Fair-0.8) for \PAT{} and representative baselines on the TIGER backbone across Sports, Toys, and Electronic.}
  \Description{Pareto frontier of accuracy and fairness.}
  \label{fig:pareto}
\endgroup
\end{table*}
\section{Experiments}
\label{sec:experiments}
In this section, we conduct extensive experiments to evaluate the effectiveness of the proposed \PAT{} objective. Our aim is to answer the following research questions (RQs):
\begin{itemize}[topsep=3pt,leftmargin=10pt,itemsep=0pt]
  \item \textbf{RQ1}: How does \PAT{} perform in overall accuracy and fairness compared to state-of-the-art debiasing baselines?
  \item \textbf{RQ2}: How effectively does \PAT{} advance the accuracy--fairness Pareto frontier and improve long-tail recommendation?
  \item \textbf{RQ3}: How do the key hyperparameters of \PAT{} influence its accuracy and fairness?
\end{itemize}

\subsection{Experimental Setup}
\label{sec:experimental-setup}

\noindentparnolinenospace{Datasets.}
To ensure a fair comparison, we conduct experiments on three widely used Amazon benchmarks~\cite{he2016ups,mcauley2015image}: \emph{Sports and Outdoors} (Sports), \emph{Toys and Games} (Toys), and \emph{Electronic}. Following standard preprocessing protocols~\citep{kang2018sasrec,NEURIPS2023_20dcab0f,SPRINT2026}, we apply 5-core filtering to remove users and items with fewer than 5 interactions, sort each user's interactions chronologically, and truncate historical sequences to a maximum length of 20. We adopt the standard leave-one-out evaluation strategy, using the most recent interaction for testing, the second most recent for validation, and the remaining for training. Dataset statistics are summarized in \cref{tab:dataset-statistics}. 

\noindentparnoline{Recommendation Backbones.}
We evaluate \PAT{} on two representative generative recommendation backbones: \textbf{TIGER}~\cite{NEURIPS2023_20dcab0f}, which employs standard RQ-VAE~\cite{zeghidour2022soundstream, Lee_2022_CVPR} for content-based semantic tokenization, and \textbf{LETTER}~\cite{wang2024letter}, which augments RQ-VAE with collaborative alignment and codebook diversity regularization. Evaluating both backbones verifies the effectiveness of \PAT{} under both pure semantic tokenization and collaboratively enhanced tokenization. We additionally include SASRec~\cite{kang2018sasrec} and HSTU~\cite{hstu2024} as conventional sequential recommendation references. Detailed backbone configurations are deferred to \cref{app:backbone-details}.

\noindentparnoline{Compared Methods.}
We compare \PAT{} against two major families of state-of-the-art debiasing baselines: 
\textbf{(1) Item-level debiasing methods}, including (i) \textit{embedding and model regularization}, \eg{} LogDet~\citep{zhang2023mitigating} (NeurIPS '23) and SPRINT~\citep{SPRINT2026} (KDD '26); and (ii) \textit{prediction regularization}, \eg{} ReSN~\citep{lin2025recommendation} (WSDM '25). 
\textbf{(2) Token-level debiasing methods for GR}, including (iii) \textit{semantic token rebalancing}, \eg{} CRAB~\citep{crab2026} and GHOST~\citep{yin2026echoesfilterbubblediagnosing}; (iv) \textit{token-level loss reweighting}, \eg{} TWMTL~\citep{tokenweighted2026}; and (v) \textit{decoder-side calibration}, \eg{} CARE~\citep{care2026} (WWW '26). 
Detailed implementations and hyperparameter configurations are provided in \cref{app:experimental-supplementary:compared-methods}.

\noindentparnoline{Evaluation Metrics.}
We evaluate recommendation performance from the perspectives of both accuracy and fairness with $K \in \{5, 10\}$. For accuracy, we report Recall/Hit Ratio (HR@$K$) and Normalized Discounted Cumulative Gain (NDCG@$K$). For exposure fairness, we adopt Fair-$0.8$@$K$~\citep{lin2025recommendation,SPRINT2026} as defined in \eqnref{eq:fair-alpha}, which measures the exposure proportion of the bottom $80\%$ long-tail items in the top-$K$ recommendations, where higher values indicate better long-tail exposure.

\subsection{Experimental Results}
\label{sec:experimental-results}
\noindentparnolinenospace{(RQ1) Overall Performance.}
\cref{table:main} summarizes the overall performance across three datasets and two backbones. 
Overall, whereas existing debiasing baselines often suffer noticeable accuracy drops (\eg{} in NDCG@$K$) when boosting long-tail exposure, \PAT{} consistently outperforms the strongest baselines across all metrics, achieving average relative improvements of \emph{+3.76\%} in accuracy and \emph{+13.03\%} in fairness (Fair-$0.8$@$K$). 
Unlike downstream item-level or decoder-side interventions that forcibly skew generation probabilities at the expense of accuracy, \PAT{} mitigates popularity bias directly within the upstream RQ-VAE tokenization stage. 
This prevents popular items from monopolizing high-frequency semantic tokens and constructs a more balanced, discriminative semantic token space for accurate autoregressive generation.

\noindentparnoline{(RQ2) Accuracy--Fairness Pareto Frontier and Long-Tail Recommendation.}
To further examine the trade-off between accuracy and long-tail exposure, \cref{fig:pareto} plots the accuracy--fairness Pareto frontier (NDCG@5 vs.\ Fair-$0.8$@5) on the TIGER backbone across Sports, Toys, and Electronic. 
Together with the \emph{+13.03\%} average gain in Fair-$0.8$@$K$ across all 12 settings in \cref{table:main}, \cref{fig:pareto} demonstrates that \PAT{} advances the accuracy--fairness Pareto frontier relative to both item-level and token-level baselines. 
This empirical evidence corroborates our analysis in \cref{sec:rethinking-popularity-bias}: equalizing semantic token popularity at the upstream quantization stage fundamentally curbs exposure amplification during beam search without compromising recommendation quality.

To intuitively illustrate how \PAT{} reshapes autoregressive decoding, \cref{tab:case-study} presents a case study on \texttt{Sports} (User 11020), whose recent interactions focus on military canteen gear and whose held-out target is a long-tail canteen pouch ($\mathrm{pop}_i = 7$). 
Under the vanilla GR model (w/o \PAT{}), the target is merged into an overcrowded root token \texttt{[217]} ($\mathrm{pop}_{1,217} = 9{,}059$, rank $2/256$) spanning $626$ general camping items. Consequently, its top recommendations default to head survival gear (e.g., \textit{Magnesium Fire Starter}, $\mathrm{pop}_i = 441$), and the target path is pruned after step $l=2$. 
In contrast, equipping the GR backbone with \PAT{} routes the target to a balanced root token \texttt{[89]} ($\mathrm{pop}_{1,89} = 925$, rank $105/256$) and a specialized prefix \texttt{[89,\,179]} that uniquely indexes two canteen pouches. This structural separation enables the target path to survive all $L=4$ beam search steps, retrieving canteen accessories across ranks 1--3 and hitting the ground-truth target at rank 5.

\begin{figure*}[!t]
  \centering
  \includegraphics[width=0.95\textwidth]{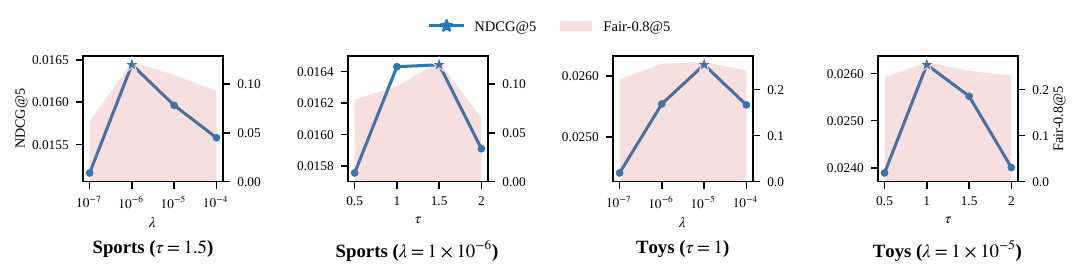}
  \caption{Hyperparameter sensitivity of \PAT{} with respect to the regularization weight and temperature on TIGER.}
  \Description{Hyperparameter sensitivity analysis.}
  \label{fig:hyperparam}
\end{figure*}

% Balance the short columns below Figure 4 when more of the case study fits on the preceding page.
\ifdim\dimexpr\pagegoal-\pagetotal\relax>6.5\baselineskip
  \enlargethispage{-3.25\baselineskip}
  \addvspace{1.25\baselineskip}
\else
  \enlargethispage{-\baselineskip}
\fi
\noindentparnoline{(RQ3) Hyperparameter Sensitivity.}
In \cref{fig:hyperparam}, we conduct a sensitivity analysis of \PAT{} to two key hyperparameters: the regularization weight $\lambda$ and temperature $\tau$. Performance across both parameters exhibits a clear peak. Specifically, $\lambda$ governs the trade-off between semantic reconstruction fidelity and token popularity balance: an overly small $\lambda$ degenerates toward popularity-agnostic quantization and fails to sufficiently alleviate token-level bias, whereas an excessively large $\lambda$ overemphasizes popularity balancing at the expense of quantization accuracy, distorting item semantics. Meanwhile, $\tau$ controls the smoothness of soft assignments: a too-small $\tau$ makes the distribution overly sharp and induces gradient instability, whereas a large $\tau$ over-smooths assignments and dilutes the debiasing signal. Overall, \PAT{} remains robust within a reasonable parameter range, facilitating practical deployment without exhaustive tuning.

\begin{table}[t]
\centering
\caption{Case study on Sports (User 11020). Recent history: \textit{Nalgene 32\,Oz Canteen Bottle} ($\mathrm{pop}_i=72$) $\to$ \textit{Rothco Vintage Canteen Carry} ($\mathrm{pop}_i=16$). Ground-truth target: \textit{Military USGI 1\,Qt Canteen Pouch} ($\mathrm{pop}_i=7$).}
\resizebox{\columnwidth}{!}{%
\begin{tabular}{l|cc}
\toprule
\textbf{} & \textbf{Vanilla GR} & \textbf{GR\,+\,\PAT{}} \\
\midrule
\textbf{Root Token} & \texttt{[217]} (Camping: $626/628$ items) & \texttt{[89]} (Pouches: $79/86$ items) \\
\textbf{Root Popularity} & $9{,}059$ (Rank: $2/256$) & $925$ (Rank: $105/256$) \\
\textbf{2-Token Prefix} & Broad outdoor equipment & \texttt{[89,\,179]} (2 canteen pouches) \\
\textbf{Target Survival} & Pruned after step $l=2$ & Survives all $L=4$ steps \\
\midrule
\textbf{Top-1 ($\mathrm{pop}_i$)} & \textit{Magnesium Fire Starter} ($441$) & \textit{G.I. Steel Canteen Cup} ($65$) \\
\textbf{Top-2 ($\mathrm{pop}_i$)} & \textit{Rothco Nylon Paracord} ($577$) & \textbf{\textit{US Military Canteen Pouch} ($30$)} \\
\textbf{Top-3 ($\mathrm{pop}_i$)} & \textit{Potable Aqua Tablets} ($250$) & \textit{OD Nylon Canteen Cover} ($28$) \\
\textbf{Target Rank} & Missed (outside Top-5) & \textbf{Hit at Rank 5} ($\mathrm{pop}_i=7$) \\
\bottomrule
\end{tabular}%
}
\label{tab:case-study}
\end{table}

\section{Related Work} \label{sec:related-work}
\noindentparnolinenospace{Sequential and Generative Recommendation.}
Sequential recommendation models dynamic user preferences from historical interactions~\citep{hidasi2015session,tang2018personalized,wang2026trustworthyrecommendationeralarge}. While conventional Transformer models~\citep{kang2018sasrec,sun2019bert4rec} perform well under the embedding-and-retrieval paradigm, they rely on atomic item IDs and struggle to scale to massive item corpora. Generative recommendation (GR)~\citep{NEURIPS2023_20dcab0f,wang2024letter,hstu2024,jiang2026tokenmixerlargescalinglargeranking,Wang_2024} instead reformulates next-item prediction as autoregressive token generation. Typically, an RQ-VAE tokenizer~\citep{zeghidour2022soundstream,Lee_2022_CVPR} quantizes item representations into tuples of discrete semantic tokens. Subsequent studies have enhanced GR by aligning codebooks with collaborative signals~\citep{wang2024letter} or refining multi-step decoding~\citep{care2026,jiang2026vstar,yang2025genplugin,zhao2026simgr}. However, these approaches remain popularity-agnostic during upstream tokenization, inadvertently inducing extreme token-level popularity bias that severely amplifies item-level popularity bias during autoregressive generation.

\noindentparnoline{Popularity Bias and Debiasing.}
Popularity bias refers to the over-recommendation of popular items over long-tail ones, which inevitably leads to unfairness and reduced accuracy~\citep{chen2023bias, Alshabanah2026upside}. Prior works trace its origins to causal confounders~\citep{wei2021model,wang2021deconfounded}, skewed interaction logs~\citep{zhang2021causal}, and embedding collapse~\citep{ohsaka2023curse,zhang2023mitigating}, addressing it via causal inference~\citep{wei2021model,wang2021deconfounded,zhang2021causal}, propensity reweighting~\citep{zhang2023model,li2025reembedding}, or spectral regularization~\citep{zhang2023mitigating,lin2025recommendation,SPRINT2026}. Yet these methods are tailored for continuous item embeddings rather than discrete token spaces. Other line of works tackle popularity bias either by reweighting downstream token-level losses~\citep{tokenweighted2026,yin2026echoesfilterbubblediagnosing} or by heuristically splitting popular tokens and assigning head prefixes to tail items~\citep{crab2026,yin2026echoesfilterbubblediagnosing}. Nonetheless, downstream reweighting cannot alter the biased item--token mapping already formed upstream, while handcrafted token adjustments struggle to balance quantization accuracy with token popularity and often require variable-length SIDs. Our work bridges this gap by introducing an end-to-end popularity-aware tokenization framework that balances token popularity at the source.

\section{Conclusion and Future Directions}
\label{sec:conclusion}

In this paper, we uncover why generative recommendation (GR) amplifies item-level popularity bias more severely than conventional recommenders: standard semantic tokenization induces extreme token-level popularity bias and clusters popular items onto dominant prefix branches, which are further amplified during autoregressive beam search. To address this root cause, we propose \PAT{}, a principled tokenization framework that incorporates an EMA-based entropy regularizer into RQ-VAE to balance the semantic token popularity distribution. Operating strictly offline with zero downstream training overhead, \PAT{} constructs a popularity-balanced prefix tree that seamlessly integrates with diverse GR backbones, consistently improving both recommendation accuracy and  fairness. In the future, we plan to explore integrating \PAT{} with complementary downstream debiasing strategies and extending popularity-aware tokenization to end-to-end GR.

\bibliographystyle{ACM-Reference-Format}
\bibliography{references}


\begin{thebibliography}{50}

%%% the Web address.

\ifx \showCODEN    \undefined \def \showCODEN     #1{\unskip}     \fi
\ifx \showISBNx    \undefined \def \showISBNx     #1{\unskip}     \fi
\ifx \showISBNxiii \undefined \def \showISBNxiii  #1{\unskip}     \fi
\ifx \showISSN     \undefined \def \showISSN      #1{\unskip}     \fi
\ifx \showLCCN     \undefined \def \showLCCN      #1{\unskip}     \fi
\ifx \shownote     \undefined \def \shownote      #1{#1}          \fi
\ifx \showarticletitle \undefined \def \showarticletitle #1{#1}   \fi
\ifx \showURL      \undefined \def \showURL       {\relax}        \fi
% invisible to TeX
\providecommand\bibfield[2]{#2}
\providecommand\bibinfo[2]{#2}
\providecommand\natexlab[1]{#1}
\providecommand\showeprint[2][]{arXiv:#2}

\bibitem[Alshabanah et~al\mbox{.}(2026)]%
        {Alshabanah2026upside}
\bibfield{author}{\bibinfo{person}{Abdulla Alshabanah}, \bibinfo{person}{Keshav
  Balasubramanian}, \bibinfo{person}{Elan Markowitz}, \bibinfo{person}{Greg
  Ver~Steeg}, {and} \bibinfo{person}{Murali Annavaram}.}
  \bibinfo{year}{2026}\natexlab{}.
\newblock \showarticletitle{The Upside of Bias: Personalizing Long-Tail Item
  Recommendations with Biased Sampling}.
\newblock \bibinfo{journal}{\emph{ACM Trans. Recomm. Syst.}}
  \bibinfo{volume}{4}, \bibinfo{number}{4}, Article \bibinfo{articleno}{52}
  (\bibinfo{year}{2026}), \bibinfo{numpages}{27}~pages.
\newblock
\href{https://doi.org/10.1145/3771279}{doi:\nolinkurl{10.1145/3771279}}


\bibitem[Chen et~al\mbox{.}(2023)]%
        {chen2023bias}
\bibfield{author}{\bibinfo{person}{Jiawei Chen}, \bibinfo{person}{Hande Dong},
  \bibinfo{person}{Xiang Wang}, \bibinfo{person}{Fuli Feng},
  \bibinfo{person}{Meng Wang}, {and} \bibinfo{person}{Xiangnan He}.}
  \bibinfo{year}{2023}\natexlab{}.
\newblock \showarticletitle{Bias and Debias in Recommender System: A Survey and
  Future Directions}.
\newblock \bibinfo{journal}{\emph{ACM Trans. Inf. Syst.}} \bibinfo{volume}{41},
  \bibinfo{number}{3}, Article \bibinfo{articleno}{67} (\bibinfo{year}{2023}),
  \bibinfo{numpages}{39}~pages.
\newblock
\showISSN{1046-8188}
\href{https://doi.org/10.1145/3564284}{doi:\nolinkurl{10.1145/3564284}}


\bibitem[Chen et~al\mbox{.}(2026)]%
        {crab2026}
\bibfield{author}{\bibinfo{person}{Ziheng Chen}, \bibinfo{person}{Zezhong Fan},
  \bibinfo{person}{Luyi Ma}, \bibinfo{person}{Jin Huang},
  \bibinfo{person}{Lalitesh Morishetti}, \bibinfo{person}{Kaushiki Nag},
  \bibinfo{person}{Sushant Kumar}, {and} \bibinfo{person}{Kannan Achan}.}
  \bibinfo{year}{2026}\natexlab{}.
\newblock \bibinfo{title}{CRAB: Codebook Rebalancing for Bias Mitigation in
  Generative Recommendation}.
\newblock
\showeprint[arxiv]{2604.05113}~[cs.IR]
\urldef\tempurl%
\url{https://arxiv.org/abs/2604.05113}
\showURL{%
\tempurl}


\bibitem[Chiu et~al\mbox{.}(2026)]%
        {tokenweighted2026}
\bibfield{author}{\bibinfo{person}{Wei-Ning Chiu}, \bibinfo{person}{Chuan-Ju
  Wang}, {and} \bibinfo{person}{Pu-Jen Cheng}.}
  \bibinfo{year}{2026}\natexlab{}.
\newblock \bibinfo{title}{Token-Weighted Multi-Target Learning for Generative
  Recommenders with Curriculum Learning}.
\newblock
\showeprint[arxiv]{2601.17787}~[cs.IR]
\urldef\tempurl%
\url{https://arxiv.org/abs/2601.17787}
\showURL{%
\tempurl}


\bibitem[Coppolillo et~al\mbox{.}(2024)]%
        {coppolillo2024balanced}
\bibfield{author}{\bibinfo{person}{Erica Coppolillo}, \bibinfo{person}{Marco
  Minici}, \bibinfo{person}{Ettore Ritacco}, \bibinfo{person}{Luciano
  Caroprese}, \bibinfo{person}{Francesco Pisani}, {and}
  \bibinfo{person}{Giuseppe Manco}.} \bibinfo{year}{2024}\natexlab{}.
\newblock \showarticletitle{Balanced Quality Score: Measuring Popularity
  Debiasing in Recommendation}.
\newblock \bibinfo{journal}{\emph{ACM Trans. Intell. Syst. Technol.}}
  \bibinfo{volume}{15}, \bibinfo{number}{4} (\bibinfo{year}{2024}),
  \bibinfo{pages}{74:1--74:27}.
\newblock
\showISSN{2157-6904}
\href{https://doi.org/10.1145/3650043}{doi:\nolinkurl{10.1145/3650043}}


\bibitem[He and McAuley(2016)]%
        {he2016ups}
\bibfield{author}{\bibinfo{person}{Ruining He} {and} \bibinfo{person}{Julian~J.
  McAuley}.} \bibinfo{year}{2016}\natexlab{}.
\newblock \showarticletitle{Ups and Downs: Modeling the Visual Evolution of
  Fashion Trends with One-Class Collaborative Filtering}. In
  \bibinfo{booktitle}{\emph{Proceedings of the 25th International Conference on
  World Wide Web, {WWW} 2016, Montreal, Canada, April 11 - 15, 2016}},
  \bibfield{editor}{\bibinfo{person}{Jacqueline Bourdeau}, \bibinfo{person}{Jim
  Hendler}, \bibinfo{person}{Roger Nkambou}, \bibinfo{person}{Ian Horrocks},
  {and} \bibinfo{person}{Ben~Y. Zhao}} (Eds.). \bibinfo{publisher}{{ACM}},
  \bibinfo{pages}{507--517}.
\newblock
\href{https://doi.org/10.1145/2872427.2883037}{doi:\nolinkurl{10.1145/2872427.2883037}}


\bibitem[Hidasi et~al\mbox{.}(2016)]%
        {hidasi2015session}
\bibfield{author}{\bibinfo{person}{Bal{\'{a}}zs Hidasi},
  \bibinfo{person}{Alexandros Karatzoglou}, \bibinfo{person}{Linas Baltrunas},
  {and} \bibinfo{person}{Domonkos Tikk}.} \bibinfo{year}{2016}\natexlab{}.
\newblock \showarticletitle{Session-based Recommendations with Recurrent Neural
  Networks}. In \bibinfo{booktitle}{\emph{4th International Conference on
  Learning Representations, {ICLR} 2016, San Juan, Puerto Rico, May 2-4, 2016,
  Conference Track Proceedings}}, \bibfield{editor}{\bibinfo{person}{Yoshua
  Bengio} {and} \bibinfo{person}{Yann LeCun}} (Eds.).
\newblock
\showeprint[arxiv]{1511.06939}
\urldef\tempurl%
\url{http://arxiv.org/abs/1511.06939}
\showURL{%
\tempurl}


\bibitem[Hou et~al\mbox{.}(2025)]%
        {hou2026surveygenerativerecommendationdata}
\bibfield{author}{\bibinfo{person}{Min Hou}, \bibinfo{person}{Le Wu},
  \bibinfo{person}{Yuxin Liao}, \bibinfo{person}{Yonghui Yang},
  \bibinfo{person}{Zhen Zhang}, \bibinfo{person}{Yu Wang},
  \bibinfo{person}{Changlong Zheng}, \bibinfo{person}{Han Wu}, {and}
  \bibinfo{person}{Richang Hong}.} \bibinfo{year}{2025}\natexlab{}.
\newblock \bibinfo{title}{A Survey on Generative Recommendation: Data, Model,
  and Tasks}.
\newblock
\showeprint[arxiv]{2510.27157}~[cs.IR]
\urldef\tempurl%
\url{https://arxiv.org/abs/2510.27157}
\showURL{%
\tempurl}


\bibitem[Hou et~al\mbox{.}(2023)]%
        {hou2023learning}
\bibfield{author}{\bibinfo{person}{Yupeng Hou}, \bibinfo{person}{Zhankui He},
  \bibinfo{person}{Julian~J. McAuley}, {and} \bibinfo{person}{Wayne~Xin Zhao}.}
  \bibinfo{year}{2023}\natexlab{}.
\newblock \showarticletitle{Learning Vector-Quantized Item Representation for
  Transferable Sequential Recommenders}. In
  \bibinfo{booktitle}{\emph{Proceedings of the {ACM} Web Conference 2023, {WWW}
  2023, Austin, TX, USA, 30 April 2023 - 4 May 2023}},
  \bibfield{editor}{\bibinfo{person}{Ying Ding}, \bibinfo{person}{Jie Tang},
  \bibinfo{person}{Juan~F. Sequeda}, \bibinfo{person}{Lora Aroyo},
  \bibinfo{person}{Carlos Castillo}, {and} \bibinfo{person}{Geert{-}Jan
  Houben}} (Eds.). \bibinfo{publisher}{{ACM}}, \bibinfo{pages}{1162--1171}.
\newblock
\showeprint[arxiv]{2210.12316}
\href{https://doi.org/10.1145/3543507.3583434}{doi:\nolinkurl{10.1145/3543507.3583434}}


\bibitem[Hua et~al\mbox{.}(2023)]%
        {Hua_2023}
\bibfield{author}{\bibinfo{person}{Wenyue Hua}, \bibinfo{person}{Shuyuan Xu},
  \bibinfo{person}{Yingqiang Ge}, {and} \bibinfo{person}{Yongfeng Zhang}.}
  \bibinfo{year}{2023}\natexlab{}.
\newblock \showarticletitle{How to Index Item IDs for Recommendation Foundation
  Models}. In \bibinfo{booktitle}{\emph{Proceedings of the Annual International
  ACM SIGIR Conference on Research and Development in Information Retrieval in
  the Asia Pacific Region}} \emph{(\bibinfo{series}{SIGIR-AP ’23})}.
  \bibinfo{publisher}{ACM}.
\newblock
\href{https://doi.org/10.1145/3624918.3625339}{doi:\nolinkurl{10.1145/3624918.3625339}}


\bibitem[Jiang et~al\mbox{.}(2026a)]%
        {jiang2026vstar}
\bibfield{author}{\bibinfo{person}{Jie Jiang}, \bibinfo{person}{Yangru Huang},
  \bibinfo{person}{Zeyu Wang}, \bibinfo{person}{Changping Wang},
  \bibinfo{person}{Yuling Xiong}, \bibinfo{person}{Jun Zhang}, {and}
  \bibinfo{person}{Huan Yu}.} \bibinfo{year}{2026}\natexlab{a}.
\newblock \bibinfo{title}{Spend Search Where It Pays: Value-Guided Structured
  Sampling and Optimization for Generative Recommendation}.
\newblock
\showeprint[arxiv]{2602.10699}~[cs.AI]
\urldef\tempurl%
\url{https://arxiv.org/abs/2602.10699}
\showURL{%
\tempurl}


\bibitem[Jiang et~al\mbox{.}(2026b)]%
        {jiang2026tokenmixerlargescalinglargeranking}
\bibfield{author}{\bibinfo{person}{Yuchen Jiang}, \bibinfo{person}{Jie Zhu},
  \bibinfo{person}{Xintian Han}, \bibinfo{person}{Hui Lu},
  \bibinfo{person}{Kunmin Bai}, \bibinfo{person}{Mingyu Yang},
  \bibinfo{person}{Shikang Wu}, \bibinfo{person}{Ruihao Zhang},
  \bibinfo{person}{Wenlin Zhao}, \bibinfo{person}{Shipeng Bai},
  \bibinfo{person}{Sijin Zhou}, \bibinfo{person}{Huizhi Yang},
  \bibinfo{person}{Tianyi Liu}, \bibinfo{person}{Wenda Liu},
  \bibinfo{person}{Ziyan Gong}, \bibinfo{person}{Haoran Ding},
  \bibinfo{person}{Zheng Chai}, \bibinfo{person}{Deping Xie},
  \bibinfo{person}{Zhe Chen}, \bibinfo{person}{Yuchao Zheng}, {and}
  \bibinfo{person}{Peng Xu}.} \bibinfo{year}{2026}\natexlab{b}.
\newblock \bibinfo{title}{TokenMixer-Large: Scaling Up Large Ranking Models in
  Industrial Recommenders}.
\newblock
\showeprint[arxiv]{2602.06563}~[cs.IR]
\urldef\tempurl%
\url{https://arxiv.org/abs/2602.06563}
\showURL{%
\tempurl}


\bibitem[Kang and McAuley(2018)]%
        {kang2018sasrec}
\bibfield{author}{\bibinfo{person}{Wang-Cheng Kang} {and}
  \bibinfo{person}{Julian McAuley}.} \bibinfo{year}{2018}\natexlab{}.
\newblock \showarticletitle{Self-Attentive Sequential Recommendation}. In
  \bibinfo{booktitle}{\emph{2018 IEEE International Conference on Data
  Mining}}. \bibinfo{pages}{197--206}.
\newblock
\href{https://doi.org/10.1109/ICDM.2018.00035}{doi:\nolinkurl{10.1109/ICDM.2018.00035}}


\bibitem[Klimashevskaia et~al\mbox{.}(2024)]%
        {klimashevskaia2024survey}
\bibfield{author}{\bibinfo{person}{Anastasiia Klimashevskaia},
  \bibinfo{person}{Dietmar Jannach}, \bibinfo{person}{Mehdi Elahi}, {and}
  \bibinfo{person}{Christoph Trattner}.} \bibinfo{year}{2024}\natexlab{}.
\newblock \showarticletitle{A survey on popularity bias in recommender
  systems}.
\newblock \bibinfo{journal}{\emph{User Modeling and User-Adapted Interaction}}
  \bibinfo{volume}{34}, \bibinfo{number}{5} (\bibinfo{year}{2024}),
  \bibinfo{pages}{1777--1834}.
\newblock


\bibitem[Lee et~al\mbox{.}(2022)]%
        {Lee_2022_CVPR}
\bibfield{author}{\bibinfo{person}{Doyup Lee}, \bibinfo{person}{Chiheon Kim},
  \bibinfo{person}{Saehoon Kim}, \bibinfo{person}{Minsu Cho}, {and}
  \bibinfo{person}{Wook{-}Shin Han}.} \bibinfo{year}{2022}\natexlab{}.
\newblock \showarticletitle{Autoregressive Image Generation using Residual
  Quantization}. In \bibinfo{booktitle}{\emph{{IEEE/CVF} Conference on Computer
  Vision and Pattern Recognition, {CVPR} 2022, New Orleans, LA, USA, June
  18-24, 2022}}. \bibinfo{publisher}{{IEEE}}, \bibinfo{pages}{11513--11522}.
\newblock
\href{https://doi.org/10.1109/CVPR52688.2022.01123}{doi:\nolinkurl{10.1109/CVPR52688.2022.01123}}


\bibitem[Lee et~al\mbox{.}(2025)]%
        {lee2026sequentialdataaugmentationgenerative}
\bibfield{author}{\bibinfo{person}{Geon Lee}, \bibinfo{person}{Bhuvesh Kumar},
  \bibinfo{person}{Clark~Mingxuan Ju}, \bibinfo{person}{Tong Zhao},
  \bibinfo{person}{Kijung Shin}, \bibinfo{person}{Neil Shah}, {and}
  \bibinfo{person}{Liam Collins}.} \bibinfo{year}{2025}\natexlab{}.
\newblock \bibinfo{title}{Sequential Data Augmentation for Generative
  Recommendation}.
\newblock
\showeprint[arxiv]{2509.13648}~[cs.LG]
\urldef\tempurl%
\url{https://arxiv.org/abs/2509.13648}
\showURL{%
\tempurl}


\bibitem[Li et~al\mbox{.}(2025)]%
        {li2025reembedding}
\bibfield{author}{\bibinfo{person}{Zihao Li}, \bibinfo{person}{Yakun Chen},
  \bibinfo{person}{Tong Zhang}, {and} \bibinfo{person}{Xianzhi Wang}.}
  \bibinfo{year}{2025}\natexlab{}.
\newblock \showarticletitle{Reembedding and Reweighting are Needed for Tail
  Item Sequential Recommendation}. In \bibinfo{booktitle}{\emph{Proceedings of
  the {ACM} on Web Conference 2025, {WWW} 2025, Sydney, NSW, Australia, 28
  April 2025- 2 May 2025}}, \bibfield{editor}{\bibinfo{person}{Guodong Long},
  \bibinfo{person}{Michale Blumestein}, \bibinfo{person}{Yi~Chang},
  \bibinfo{person}{Liane Lewin{-}Eytan}, \bibinfo{person}{Zi~Helen Huang},
  {and} \bibinfo{person}{Elad Yom{-}Tov}} (Eds.). \bibinfo{publisher}{{ACM}},
  \bibinfo{pages}{4925--4936}.
\newblock
\href{https://doi.org/10.1145/3696410.3714572}{doi:\nolinkurl{10.1145/3696410.3714572}}


\bibitem[Lin et~al\mbox{.}(2025)]%
        {lin2025recommendation}
\bibfield{author}{\bibinfo{person}{Siyi Lin}, \bibinfo{person}{Chongming Gao},
  \bibinfo{person}{Jiawei Chen}, \bibinfo{person}{Sheng Zhou},
  \bibinfo{person}{Binbin Hu}, \bibinfo{person}{Yan Feng},
  \bibinfo{person}{Chun Chen}, {and} \bibinfo{person}{Can Wang}.}
  \bibinfo{year}{2025}\natexlab{}.
\newblock \showarticletitle{How do recommendation models amplify popularity
  bias? An analysis from the spectral perspective}. In
  \bibinfo{booktitle}{\emph{Proceedings of the Eighteenth ACM International
  Conference on Web Search and Data Mining}}. \bibinfo{pages}{659--668}.
\newblock


\bibitem[Lin et~al\mbox{.}(2026)]%
        {care2026}
\bibfield{author}{\bibinfo{person}{Xinyu Lin}, \bibinfo{person}{Pengyuan Liu},
  \bibinfo{person}{Wenjie Wang}, \bibinfo{person}{Yicheng Hu},
  \bibinfo{person}{Chen Xu}, \bibinfo{person}{Fuli Feng},
  \bibinfo{person}{Qifan Wang}, {and} \bibinfo{person}{Tat{-}Seng Chua}.}
  \bibinfo{year}{2026}\natexlab{}.
\newblock \showarticletitle{Bringing Reasoning to Generative Recommendation
  Through the Lens of Cascaded Ranking}. In
  \bibinfo{booktitle}{\emph{Proceedings of the {ACM} Web Conference 2026, {WWW}
  2026, Dubai, United Arab Emirates, originally scheduled for April 13-17,
  2026, rescheduled for June 29 - July 3, 2026}},
  \bibfield{editor}{\bibinfo{person}{Hakim Hacid}, \bibinfo{person}{Yoelle
  Maarek}, \bibinfo{person}{Francesco Bonchi}, \bibinfo{person}{Ido Guy}, {and}
  \bibinfo{person}{Emine Yilmaz}} (Eds.). \bibinfo{publisher}{{ACM}},
  \bibinfo{pages}{8939--8949}.
\newblock
\href{https://doi.org/10.1145/3774904.3792980}{doi:\nolinkurl{10.1145/3774904.3792980}}


\bibitem[Loshchilov and Hutter(2019)]%
        {loshchilov2017decoupled}
\bibfield{author}{\bibinfo{person}{Ilya Loshchilov} {and}
  \bibinfo{person}{Frank Hutter}.} \bibinfo{year}{2019}\natexlab{}.
\newblock \showarticletitle{Decoupled Weight Decay Regularization}. In
  \bibinfo{booktitle}{\emph{7th International Conference on Learning
  Representations, {ICLR} 2019, New Orleans, LA, USA, May 6-9, 2019}}.
  \bibinfo{publisher}{OpenReview.net}.
\newblock
\urldef\tempurl%
\url{https://openreview.net/forum?id=Bkg6RiCqY7}
\showURL{%
\tempurl}


\bibitem[McAuley et~al\mbox{.}(2015)]%
        {mcauley2015image}
\bibfield{author}{\bibinfo{person}{Julian~J. McAuley},
  \bibinfo{person}{Christopher Targett}, \bibinfo{person}{Qinfeng Shi}, {and}
  \bibinfo{person}{Anton van~den Hengel}.} \bibinfo{year}{2015}\natexlab{}.
\newblock \showarticletitle{Image-Based Recommendations on Styles and
  Substitutes}. In \bibinfo{booktitle}{\emph{Proceedings of the 38th
  International {ACM} {SIGIR} Conference on Research and Development in
  Information Retrieval, Santiago, Chile, August 9-13, 2015}},
  \bibfield{editor}{\bibinfo{person}{Ricardo Baeza{-}Yates},
  \bibinfo{person}{Mounia Lalmas}, \bibinfo{person}{Alistair Moffat}, {and}
  \bibinfo{person}{Berthier~A. Ribeiro{-}Neto}} (Eds.).
  \bibinfo{publisher}{{ACM}}, \bibinfo{pages}{43--52}.
\newblock
\href{https://doi.org/10.1145/2766462.2767755}{doi:\nolinkurl{10.1145/2766462.2767755}}


\bibitem[Morales{-}Brotons et~al\mbox{.}(2024)]%
        {moralesbrotons2024exponentialma}
\bibfield{author}{\bibinfo{person}{Daniel Morales{-}Brotons},
  \bibinfo{person}{Thijs Vogels}, {and} \bibinfo{person}{Hadrien Hendrikx}.}
  \bibinfo{year}{2024}\natexlab{}.
\newblock \showarticletitle{Exponential Moving Average of Weights in Deep
  Learning: Dynamics and Benefits}.
\newblock \bibinfo{journal}{\emph{Trans. Mach. Learn. Res.}}
  \bibinfo{volume}{2024} (\bibinfo{year}{2024}).
\newblock
\showeprint[arxiv]{2411.18704}
\urldef\tempurl%
\url{https://openreview.net/forum?id=2M9CUnYnBA}
\showURL{%
\tempurl}


\bibitem[Ni et~al\mbox{.}(2022)]%
        {ni2022sentence}
\bibfield{author}{\bibinfo{person}{Jianmo Ni}, \bibinfo{person}{Gustavo
  Hernandez~Abrego}, \bibinfo{person}{Noah Constant}, \bibinfo{person}{Ji Ma},
  \bibinfo{person}{Keith Hall}, \bibinfo{person}{Daniel Cer}, {and}
  \bibinfo{person}{Yinfei Yang}.} \bibinfo{year}{2022}\natexlab{}.
\newblock \showarticletitle{Sentence-T5: Scalable Sentence Encoders from
  Pre-trained Text-to-Text Models}. In \bibinfo{booktitle}{\emph{Findings of
  the Association for Computational Linguistics: ACL 2022}},
  \bibfield{editor}{\bibinfo{person}{Smaranda Muresan},
  \bibinfo{person}{Preslav Nakov}, {and} \bibinfo{person}{Aline Villavicencio}}
  (Eds.). \bibinfo{publisher}{Association for Computational Linguistics},
  \bibinfo{address}{Dublin, Ireland}, \bibinfo{pages}{1864--1874}.
\newblock
\href{https://doi.org/10.18653/v1/2022.findings-acl.146}{doi:\nolinkurl{10.18653/v1/2022.findings-acl.146}}


\bibitem[Ohsaka and Togashi(2023)]%
        {ohsaka2023curse}
\bibfield{author}{\bibinfo{person}{Naoto Ohsaka} {and} \bibinfo{person}{Riku
  Togashi}.} \bibinfo{year}{2023}\natexlab{}.
\newblock \showarticletitle{Curse of "Low" Dimensionality in Recommender
  Systems}. In \bibinfo{booktitle}{\emph{Proceedings of the 46th International
  {ACM} {SIGIR} Conference on Research and Development in Information
  Retrieval, {SIGIR} 2023, Taipei, Taiwan, July 23-27, 2023}},
  \bibfield{editor}{\bibinfo{person}{Hsin{-}Hsi Chen},
  \bibinfo{person}{Wei{-}Jou~(Edward) Duh}, \bibinfo{person}{Hen{-}Hsen Huang},
  \bibinfo{person}{Makoto~P. Kato}, \bibinfo{person}{Josiane Mothe}, {and}
  \bibinfo{person}{Barbara Poblete}} (Eds.). \bibinfo{publisher}{{ACM}},
  \bibinfo{pages}{537--547}.
\newblock
\href{https://doi.org/10.1145/3539618.3591659}{doi:\nolinkurl{10.1145/3539618.3591659}}


\bibitem[Raffel et~al\mbox{.}(2020)]%
        {raffel2020exploring}
\bibfield{author}{\bibinfo{person}{Colin Raffel}, \bibinfo{person}{Noam
  Shazeer}, \bibinfo{person}{Adam Roberts}, \bibinfo{person}{Katherine Lee},
  \bibinfo{person}{Sharan Narang}, \bibinfo{person}{Michael Matena},
  \bibinfo{person}{Yanqi Zhou}, \bibinfo{person}{Wei Li}, {and}
  \bibinfo{person}{Peter~J. Liu}.} \bibinfo{year}{2020}\natexlab{}.
\newblock \showarticletitle{Exploring the Limits of Transfer Learning with a
  Unified Text-to-Text Transformer}.
\newblock \bibinfo{journal}{\emph{J. Mach. Learn. Res.}}  \bibinfo{volume}{21}
  (\bibinfo{year}{2020}), \bibinfo{pages}{140:1--140:67}.
\newblock
\urldef\tempurl%
\url{http://jmlr.org/papers/v21/20-074.html}
\showURL{%
\tempurl}


\bibitem[Rajput et~al\mbox{.}(2023)]%
        {NEURIPS2023_20dcab0f}
\bibfield{author}{\bibinfo{person}{Shashank Rajput}, \bibinfo{person}{Nikhil
  Mehta}, \bibinfo{person}{Anima Singh}, \bibinfo{person}{Raghunandan~Hulikal
  Keshavan}, \bibinfo{person}{Trung Vu}, \bibinfo{person}{Lukasz Heldt},
  \bibinfo{person}{Lichan Hong}, \bibinfo{person}{Yi Tay},
  \bibinfo{person}{Vinh~Q. Tran}, \bibinfo{person}{Jonah Samost},
  \bibinfo{person}{Maciej Kula}, \bibinfo{person}{Ed~H. Chi}, {and}
  \bibinfo{person}{Mahesh Sathiamoorthy}.} \bibinfo{year}{2023}\natexlab{}.
\newblock \showarticletitle{Recommender Systems with Generative Retrieval}. In
  \bibinfo{booktitle}{\emph{Advances in Neural Information Processing Systems
  36: Annual Conference on Neural Information Processing Systems 2023, NeurIPS
  2023, New Orleans, LA, USA, December 10 - 16, 2023}},
  \bibfield{editor}{\bibinfo{person}{Alice Oh}, \bibinfo{person}{Tristan
  Naumann}, \bibinfo{person}{Amir Globerson}, \bibinfo{person}{Kate Saenko},
  \bibinfo{person}{Moritz Hardt}, {and} \bibinfo{person}{Sergey Levine}}
  (Eds.).
\newblock
\urldef\tempurl%
\url{http://papers.nips.cc/paper\_files/paper/2023/hash/20dcab0f14046a5c6b02b61da9f13229-Abstract-Conference.html}
\showURL{%
\tempurl}


\bibitem[Sun et~al\mbox{.}(2019)]%
        {sun2019bert4rec}
\bibfield{author}{\bibinfo{person}{Fei Sun}, \bibinfo{person}{Jun Liu},
  \bibinfo{person}{Jian Wu}, \bibinfo{person}{Changhua Pei},
  \bibinfo{person}{Xiao Lin}, \bibinfo{person}{Wenwu Ou}, {and}
  \bibinfo{person}{Peng Jiang}.} \bibinfo{year}{2019}\natexlab{}.
\newblock \showarticletitle{BERT4Rec: Sequential Recommendation with
  Bidirectional Encoder Representations from Transformer}. In
  \bibinfo{booktitle}{\emph{Proceedings of the 28th {ACM} International
  Conference on Information and Knowledge Management, {CIKM} 2019, Beijing,
  China, November 3-7, 2019}}, \bibfield{editor}{\bibinfo{person}{Wenwu Zhu},
  \bibinfo{person}{Dacheng Tao}, \bibinfo{person}{Xueqi Cheng},
  \bibinfo{person}{Peng Cui}, \bibinfo{person}{Elke~A. Rundensteiner},
  \bibinfo{person}{David Carmel}, \bibinfo{person}{Qi~He}, {and}
  \bibinfo{person}{Jeffrey~Xu Yu}} (Eds.). \bibinfo{publisher}{{ACM}},
  \bibinfo{pages}{1441--1450}.
\newblock
\href{https://doi.org/10.1145/3357384.3357895}{doi:\nolinkurl{10.1145/3357384.3357895}}


\bibitem[Tang and Wang(2018)]%
        {tang2018personalized}
\bibfield{author}{\bibinfo{person}{Jiaxi Tang} {and} \bibinfo{person}{Ke
  Wang}.} \bibinfo{year}{2018}\natexlab{}.
\newblock \showarticletitle{Personalized Top-N Sequential Recommendation via
  Convolutional Sequence Embedding}. In \bibinfo{booktitle}{\emph{Proceedings
  of the Eleventh {ACM} International Conference on Web Search and Data Mining,
  {WSDM} 2018, Marina Del Rey, CA, USA, February 5-9, 2018}},
  \bibfield{editor}{\bibinfo{person}{Yi~Chang}, \bibinfo{person}{Chengxiang
  Zhai}, \bibinfo{person}{Yan Liu}, {and} \bibinfo{person}{Yoelle Maarek}}
  (Eds.). \bibinfo{publisher}{{ACM}}, \bibinfo{pages}{565--573}.
\newblock
\href{https://doi.org/10.1145/3159652.3159656}{doi:\nolinkurl{10.1145/3159652.3159656}}


\bibitem[van~den Oord et~al\mbox{.}(2017)]%
        {van2017}
\bibfield{author}{\bibinfo{person}{A{\"{a}}ron van~den Oord},
  \bibinfo{person}{Oriol Vinyals}, {and} \bibinfo{person}{Koray Kavukcuoglu}.}
  \bibinfo{year}{2017}\natexlab{}.
\newblock \showarticletitle{Neural Discrete Representation Learning}. In
  \bibinfo{booktitle}{\emph{Advances in Neural Information Processing Systems
  30: Annual Conference on Neural Information Processing Systems 2017, December
  4-9, 2017, Long Beach, CA, {USA}}},
  \bibfield{editor}{\bibinfo{person}{Isabelle Guyon}, \bibinfo{person}{Ulrike
  von Luxburg}, \bibinfo{person}{Samy Bengio}, \bibinfo{person}{Hanna~M.
  Wallach}, \bibinfo{person}{Rob Fergus}, \bibinfo{person}{S.~V.~N.
  Vishwanathan}, {and} \bibinfo{person}{Roman Garnett}} (Eds.).
  \bibinfo{pages}{6306--6315}.
\newblock
\urldef\tempurl%
\url{https://proceedings.neurips.cc/paper/2017/hash/7a98af17e63a0ac09ce2e96d03992fbc-Abstract.html}
\showURL{%
\tempurl}


\bibitem[Wang et~al\mbox{.}(2024b)]%
        {wang2024distributionally}
\bibfield{author}{\bibinfo{person}{Bohao Wang}, \bibinfo{person}{Jiawei Chen},
  \bibinfo{person}{Changdong Li}, \bibinfo{person}{Sheng Zhou},
  \bibinfo{person}{Qihao Shi}, \bibinfo{person}{Yang Gao}, \bibinfo{person}{Yan
  Feng}, \bibinfo{person}{Chun Chen}, {and} \bibinfo{person}{Can Wang}.}
  \bibinfo{year}{2024}\natexlab{b}.
\newblock \showarticletitle{Distributionally Robust Graph-based Recommendation
  System}. In \bibinfo{booktitle}{\emph{Proceedings of the {ACM} on Web
  Conference 2024, {WWW} 2024, Singapore, May 13-17, 2024}},
  \bibfield{editor}{\bibinfo{person}{Tat{-}Seng Chua},
  \bibinfo{person}{Chong{-}Wah Ngo}, \bibinfo{person}{Ravi Kumar},
  \bibinfo{person}{Hady~W. Lauw}, {and} \bibinfo{person}{Roy~Ka{-}Wei Lee}}
  (Eds.). \bibinfo{publisher}{{ACM}}, \bibinfo{pages}{3777--3788}.
\newblock
\href{https://doi.org/10.1145/3589334.3645598}{doi:\nolinkurl{10.1145/3589334.3645598}}


\bibitem[Wang et~al\mbox{.}(2026a)]%
        {wang2026does}
\bibfield{author}{\bibinfo{person}{Bohao Wang}, \bibinfo{person}{Jiawei Chen},
  \bibinfo{person}{Feng Liu}, \bibinfo{person}{Changwang Zhang},
  \bibinfo{person}{Jun Wang}, \bibinfo{person}{Canghong Jin},
  \bibinfo{person}{Chun Chen}, {and} \bibinfo{person}{Can Wang}.}
  \bibinfo{year}{2026}\natexlab{a}.
\newblock \showarticletitle{Does {LLM} Focus on the Right Words? Mitigating
  Context Bias in LLM-based Recommenders}. In
  \bibinfo{booktitle}{\emph{Proceedings of the {ACM} Web Conference 2026, {WWW}
  2026, Dubai, United Arab Emirates, originally scheduled for April 13-17,
  2026, rescheduled for June 29 - July 3, 2026}},
  \bibfield{editor}{\bibinfo{person}{Hakim Hacid}, \bibinfo{person}{Yoelle
  Maarek}, \bibinfo{person}{Francesco Bonchi}, \bibinfo{person}{Ido Guy}, {and}
  \bibinfo{person}{Emine Yilmaz}} (Eds.). \bibinfo{publisher}{{ACM}},
  \bibinfo{pages}{6688--6699}.
\newblock
\href{https://doi.org/10.1145/3774904.3792607}{doi:\nolinkurl{10.1145/3774904.3792607}}


\bibitem[Wang et~al\mbox{.}(2026b)]%
        {wang2026trustworthyrecommendationeralarge}
\bibfield{author}{\bibinfo{person}{Bohao Wang}, \bibinfo{person}{Yu Cui},
  \bibinfo{person}{Zhenxiang Xu}, \bibinfo{person}{Jujia Zhao},
  \bibinfo{person}{Chenxiao Fan}, \bibinfo{person}{Jizhi Zhang},
  \bibinfo{person}{Weiqin Yang}, \bibinfo{person}{Shengjia Zhang},
  \bibinfo{person}{Sirui Chen}, \bibinfo{person}{Yang Zhang},
  \bibinfo{person}{Xiaoyan Zhao}, \bibinfo{person}{Wenjie Wang},
  \bibinfo{person}{Chongming Gao}, \bibinfo{person}{Fuli Feng},
  \bibinfo{person}{Xiangnan He}, {and} \bibinfo{person}{Jiawei Chen}.}
  \bibinfo{year}{2026}\natexlab{b}.
\newblock \bibinfo{title}{Trustworthy Recommendation in the Era of Large
  Language Models: Opportunities and Challenges}.
\newblock
\showeprint[arxiv]{2606.00540}~[cs.IR]
\urldef\tempurl%
\url{https://arxiv.org/abs/2606.00540}
\showURL{%
\tempurl}


\bibitem[Wang et~al\mbox{.}(2024a)]%
        {wang2024letter}
\bibfield{author}{\bibinfo{person}{Wenjie Wang}, \bibinfo{person}{Honghui Bao},
  \bibinfo{person}{Xinyu Lin}, \bibinfo{person}{Jizhi Zhang},
  \bibinfo{person}{Yongqi Li}, \bibinfo{person}{Fuli Feng},
  \bibinfo{person}{See-Kiong Ng}, {and} \bibinfo{person}{Tat-Seng Chua}.}
  \bibinfo{year}{2024}\natexlab{a}.
\newblock \showarticletitle{Learnable Item Tokenization for Generative
  Recommendation}. In \bibinfo{booktitle}{\emph{Proceedings of the 33rd ACM
  International Conference on Information and Knowledge Management}}.
  \bibinfo{pages}{2400--2409}.
\newblock
\href{https://doi.org/10.1145/3627673.3679569}{doi:\nolinkurl{10.1145/3627673.3679569}}


\bibitem[Wang et~al\mbox{.}(2021)]%
        {wang2021deconfounded}
\bibfield{author}{\bibinfo{person}{Wenjie Wang}, \bibinfo{person}{Fuli Feng},
  \bibinfo{person}{Xiangnan He}, \bibinfo{person}{Xiang Wang}, {and}
  \bibinfo{person}{Tat{-}Seng Chua}.} \bibinfo{year}{2021}\natexlab{}.
\newblock \showarticletitle{Deconfounded Recommendation for Alleviating Bias
  Amplification}. In \bibinfo{booktitle}{\emph{{KDD} '21: The 27th {ACM}
  {SIGKDD} Conference on Knowledge Discovery and Data Mining, Virtual Event,
  Singapore, August 14-18, 2021}}, \bibfield{editor}{\bibinfo{person}{Feida
  Zhu}, \bibinfo{person}{Beng~Chin Ooi}, {and} \bibinfo{person}{Chunyan Miao}}
  (Eds.). \bibinfo{publisher}{{ACM}}, \bibinfo{pages}{1717--1725}.
\newblock
\href{https://doi.org/10.1145/3447548.3467249}{doi:\nolinkurl{10.1145/3447548.3467249}}


\bibitem[Wang et~al\mbox{.}(2023)]%
        {wang2024generativerecommendationnextgenerationrecommender}
\bibfield{author}{\bibinfo{person}{Wenjie Wang}, \bibinfo{person}{Xinyu Lin},
  \bibinfo{person}{Fuli Feng}, \bibinfo{person}{Xiangnan He}, {and}
  \bibinfo{person}{Tat-Seng Chua}.} \bibinfo{year}{2023}\natexlab{}.
\newblock \bibinfo{title}{Generative Recommendation: Towards Next-generation
  Recommender Paradigm}.
\newblock
\showeprint[arxiv]{2304.03516}~[cs.IR]
\urldef\tempurl%
\url{https://arxiv.org/abs/2304.03516}
\showURL{%
\tempurl}


\bibitem[Wang et~al\mbox{.}(2024c)]%
        {Wang_2024}
\bibfield{author}{\bibinfo{person}{Yidan Wang}, \bibinfo{person}{Zhaochun Ren},
  \bibinfo{person}{Weiwei Sun}, \bibinfo{person}{Jiyuan Yang},
  \bibinfo{person}{Zhixiang Liang}, \bibinfo{person}{Xin Chen},
  \bibinfo{person}{Ruobing Xie}, \bibinfo{person}{Su Yan}, \bibinfo{person}{Xu
  Zhang}, \bibinfo{person}{Pengjie Ren}, \bibinfo{person}{Zhumin Chen}, {and}
  \bibinfo{person}{Xin Xin}.} \bibinfo{year}{2024}\natexlab{c}.
\newblock \showarticletitle{Content-Based Collaborative Generation for
  Recommender Systems}. In \bibinfo{booktitle}{\emph{Proceedings of the 33rd
  ACM International Conference on Information and Knowledge Management}}
  \emph{(\bibinfo{series}{CIKM ’24})}. \bibinfo{publisher}{ACM}.
\newblock
\href{https://doi.org/10.1145/3627673.3679692}{doi:\nolinkurl{10.1145/3627673.3679692}}


\bibitem[Wei et~al\mbox{.}(2021)]%
        {wei2021model}
\bibfield{author}{\bibinfo{person}{Tianxin Wei}, \bibinfo{person}{Fuli Feng},
  \bibinfo{person}{Jiawei Chen}, \bibinfo{person}{Ziwei Wu},
  \bibinfo{person}{Jinfeng Yi}, {and} \bibinfo{person}{Xiangnan He}.}
  \bibinfo{year}{2021}\natexlab{}.
\newblock \showarticletitle{Model-Agnostic Counterfactual Reasoning for
  Eliminating Popularity Bias in Recommender System}. In
  \bibinfo{booktitle}{\emph{{KDD} '21: The 27th {ACM} {SIGKDD} Conference on
  Knowledge Discovery and Data Mining, Virtual Event, Singapore, August 14-18,
  2021}}, \bibfield{editor}{\bibinfo{person}{Feida Zhu},
  \bibinfo{person}{Beng~Chin Ooi}, {and} \bibinfo{person}{Chunyan Miao}}
  (Eds.). \bibinfo{publisher}{{ACM}}, \bibinfo{pages}{1791--1800}.
\newblock
\href{https://doi.org/10.1145/3447548.3467289}{doi:\nolinkurl{10.1145/3447548.3467289}}


\bibitem[Xing et~al\mbox{.}(2025)]%
        {xing2026reg4recreasoningenhancedgenerativemodel}
\bibfield{author}{\bibinfo{person}{Haibo Xing}, \bibinfo{person}{Hao Deng},
  \bibinfo{person}{Yucheng Mao}, \bibinfo{person}{Lingyu Mu},
  \bibinfo{person}{Jinxin Hu}, \bibinfo{person}{Yi Xu}, \bibinfo{person}{Hao
  Zhang}, \bibinfo{person}{Jiahao Wang}, \bibinfo{person}{Shizhun Wang},
  \bibinfo{person}{Yu Zhang}, \bibinfo{person}{Xiaoyi Zeng}, {and}
  \bibinfo{person}{Jing Zhang}.} \bibinfo{year}{2025}\natexlab{}.
\newblock \bibinfo{title}{REG4Rec: Reasoning-Enhanced Generative Model for
  Large-Scale Recommendation Systems}.
\newblock
\showeprint[arxiv]{2508.15308}~[cs.IR]
\urldef\tempurl%
\url{https://arxiv.org/abs/2508.15308}
\showURL{%
\tempurl}


\bibitem[Yang et~al\mbox{.}(2026c)]%
        {yang2025genplugin}
\bibfield{author}{\bibinfo{person}{Kun Yang}, \bibinfo{person}{Siyao Zheng},
  \bibinfo{person}{Tianyi Li}, \bibinfo{person}{Xiaodong Li}, {and}
  \bibinfo{person}{Hui Li}.} \bibinfo{year}{2026}\natexlab{c}.
\newblock \showarticletitle{GenPlugin: A Plug-and-Play Framework for Long-Tail
  Generative Recommendation with Exposure Bias Mitigation}. In
  \bibinfo{booktitle}{\emph{Database Systems for Advanced Applications: 31st
  International Conference, DASFAA 2026, Jeju, South Korea, April 27-30, 2026,
  Proceedings, Part I}}. \bibinfo{publisher}{Springer-Verlag},
  \bibinfo{address}{Berlin, Heidelberg}, \bibinfo{pages}{504–519}.
\newblock
\showISBNx{978-981-92-0362-8}
\href{https://doi.org/10.1007/978-981-92-0363-5_31}{doi:\nolinkurl{10.1007/978-981-92-0363-5_31}}


\bibitem[Yang et~al\mbox{.}(2026a)]%
        {SPRINT2026}
\bibfield{author}{\bibinfo{person}{Weiqin Yang}, \bibinfo{person}{Yue Pan},
  \bibinfo{person}{Chongming Gao}, \bibinfo{person}{Sheng Zhou},
  \bibinfo{person}{Xiang Wang}, \bibinfo{person}{Can Wang}, {and}
  \bibinfo{person}{Jiawei Chen}.} \bibinfo{year}{2026}\natexlab{a}.
\newblock \showarticletitle{The Pitfall of Scaling Up: Uncovering and
  Mitigating Popularity Bias Amplification in Scaling Transformer-based
  Recommenders}. In \bibinfo{booktitle}{\emph{Proceedings of the 32nd ACM
  SIGKDD Conference on Knowledge Discovery and Data Mining V.2}} (Jeju Island,
  Republic of Korea) \emph{(\bibinfo{series}{KDD '26})}.
  \bibinfo{publisher}{Association for Computing Machinery},
  \bibinfo{address}{New York, NY, USA}, \bibinfo{pages}{6044–6055}.
\newblock
\showISBNx{9798400722592}
\href{https://doi.org/10.1145/3770855.3818185}{doi:\nolinkurl{10.1145/3770855.3818185}}


\bibitem[Yang et~al\mbox{.}(2026b)]%
        {BEAR2026}
\bibfield{author}{\bibinfo{person}{Weiqin Yang}, \bibinfo{person}{Bohao Wang},
  \bibinfo{person}{Zhenxiang Xu}, \bibinfo{person}{Jiawei Chen},
  \bibinfo{person}{Shengjia Zhang}, \bibinfo{person}{Jingbang Chen},
  \bibinfo{person}{Canghong Jin}, {and} \bibinfo{person}{Can Wang}.}
  \bibinfo{year}{2026}\natexlab{b}.
\newblock \showarticletitle{BEAR: Towards Beam-Search-Aware Optimization for
  Recommendation with Large Language Models}. In
  \bibinfo{booktitle}{\emph{Proceedings of the 49th International ACM SIGIR
  Conference on Research and Development in Information Retrieval}}.
  \bibinfo{publisher}{ACM}.
\newblock
\href{https://doi.org/10.1145/3805712.3809533}{doi:\nolinkurl{10.1145/3805712.3809533}}


\bibitem[Yin et~al\mbox{.}(2026)]%
        {yin2026echoesfilterbubblediagnosing}
\bibfield{author}{\bibinfo{person}{Jun Yin}, \bibinfo{person}{Bangguo Zhu},
  \bibinfo{person}{Peng Huo}, \bibinfo{person}{Ruochen Liu},
  \bibinfo{person}{Hao Chen}, \bibinfo{person}{Senzhang Wang},
  \bibinfo{person}{Shirui Pan}, {and} \bibinfo{person}{Chengqi Zhang}.}
  \bibinfo{year}{2026}\natexlab{}.
\newblock \bibinfo{title}{Echoes in Filter Bubble: Diagnosing and Curing
  Popularity Bias in Generative Recommenders}.
\newblock
\showeprint[arxiv]{2605.16825}~[cs.IR]
\urldef\tempurl%
\url{https://arxiv.org/abs/2605.16825}
\showURL{%
\tempurl}


\bibitem[Zeghidour et~al\mbox{.}(2022)]%
        {zeghidour2022soundstream}
\bibfield{author}{\bibinfo{person}{Neil Zeghidour}, \bibinfo{person}{Alejandro
  Luebs}, \bibinfo{person}{Ahmed Omran}, \bibinfo{person}{Jan Skoglund}, {and}
  \bibinfo{person}{Marco Tagliasacchi}.} \bibinfo{year}{2022}\natexlab{}.
\newblock \showarticletitle{SoundStream: An End-to-End Neural Audio Codec}.
\newblock \bibinfo{journal}{\emph{IEEE/ACM Transactions on Audio, Speech, and
  Language Processing}}  \bibinfo{volume}{30} (\bibinfo{year}{2022}),
  \bibinfo{pages}{495--507}.
\newblock
\href{https://doi.org/10.1109/TASLP.2021.3129994}{doi:\nolinkurl{10.1109/TASLP.2021.3129994}}


\bibitem[Zhai et~al\mbox{.}(2024)]%
        {hstu2024}
\bibfield{author}{\bibinfo{person}{Jiaqi Zhai}, \bibinfo{person}{Lucy Liao},
  \bibinfo{person}{Xing Liu}, \bibinfo{person}{Yueming Wang},
  \bibinfo{person}{Rui Li}, \bibinfo{person}{Xuan Cao}, \bibinfo{person}{Leon
  Gao}, \bibinfo{person}{Zhaojie Gong}, \bibinfo{person}{Fangda Gu},
  \bibinfo{person}{Jiayuan He}, \bibinfo{person}{Yinghai Lu}, {and}
  \bibinfo{person}{Yu Shi}.} \bibinfo{year}{2024}\natexlab{}.
\newblock \showarticletitle{Actions Speak Louder than Words: Trillion-Parameter
  Sequential Transducers for Generative Recommendations}. In
  \bibinfo{booktitle}{\emph{Forty-first International Conference on Machine
  Learning, {ICML} 2024, Vienna, Austria, July 21-27, 2024}}.
  \bibinfo{publisher}{OpenReview.net}.
\newblock
\urldef\tempurl%
\url{https://openreview.net/forum?id=xye7iNsgXn}
\showURL{%
\tempurl}


\bibitem[Zhang et~al\mbox{.}(2023a)]%
        {zhang2023invariant}
\bibfield{author}{\bibinfo{person}{An Zhang}, \bibinfo{person}{Jingnan Zheng},
  \bibinfo{person}{Xiang Wang}, \bibinfo{person}{Yancheng Yuan}, {and}
  \bibinfo{person}{Tat{-}Seng Chua}.} \bibinfo{year}{2023}\natexlab{a}.
\newblock \showarticletitle{Invariant Collaborative Filtering to Popularity
  Distribution Shift}. In \bibinfo{booktitle}{\emph{Proceedings of the {ACM}
  Web Conference 2023, {WWW} 2023, Austin, TX, USA, 30 April 2023 - 4 May
  2023}}, \bibfield{editor}{\bibinfo{person}{Ying Ding}, \bibinfo{person}{Jie
  Tang}, \bibinfo{person}{Juan~F. Sequeda}, \bibinfo{person}{Lora Aroyo},
  \bibinfo{person}{Carlos Castillo}, {and} \bibinfo{person}{Geert{-}Jan
  Houben}} (Eds.). \bibinfo{publisher}{{ACM}}, \bibinfo{pages}{1240--1251}.
\newblock
\href{https://doi.org/10.1145/3543507.3583461}{doi:\nolinkurl{10.1145/3543507.3583461}}


\bibitem[Zhang and Shen(2023)]%
        {zhang2023model}
\bibfield{author}{\bibinfo{person}{Fan Zhang} {and} \bibinfo{person}{Qijie
  Shen}.} \bibinfo{year}{2023}\natexlab{}.
\newblock \showarticletitle{A Model-Agnostic Popularity Debias Training
  Framework for Click-Through Rate Prediction in Recommender System}. In
  \bibinfo{booktitle}{\emph{Proceedings of the 46th International {ACM} {SIGIR}
  Conference on Research and Development in Information Retrieval, {SIGIR}
  2023, Taipei, Taiwan, July 23-27, 2023}},
  \bibfield{editor}{\bibinfo{person}{Hsin{-}Hsi Chen},
  \bibinfo{person}{Wei{-}Jou~(Edward) Duh}, \bibinfo{person}{Hen{-}Hsen Huang},
  \bibinfo{person}{Makoto~P. Kato}, \bibinfo{person}{Josiane Mothe}, {and}
  \bibinfo{person}{Barbara Poblete}} (Eds.). \bibinfo{publisher}{{ACM}},
  \bibinfo{pages}{1760--1764}.
\newblock
\href{https://doi.org/10.1145/3539618.3591939}{doi:\nolinkurl{10.1145/3539618.3591939}}


\bibitem[Zhang et~al\mbox{.}(2021)]%
        {zhang2021causal}
\bibfield{author}{\bibinfo{person}{Yang Zhang}, \bibinfo{person}{Fuli Feng},
  \bibinfo{person}{Xiangnan He}, \bibinfo{person}{Tianxin Wei},
  \bibinfo{person}{Chonggang Song}, \bibinfo{person}{Guohui Ling}, {and}
  \bibinfo{person}{Yongdong Zhang}.} \bibinfo{year}{2021}\natexlab{}.
\newblock \showarticletitle{Causal Intervention for Leveraging Popularity Bias
  in Recommendation}. In \bibinfo{booktitle}{\emph{{SIGIR} '21: The 44th
  International {ACM} {SIGIR} Conference on Research and Development in
  Information Retrieval, Virtual Event, Canada, July 11-15, 2021}},
  \bibfield{editor}{\bibinfo{person}{Fernando Diaz}, \bibinfo{person}{Chirag
  Shah}, \bibinfo{person}{Torsten Suel}, \bibinfo{person}{Pablo Castells},
  \bibinfo{person}{Rosie Jones}, {and} \bibinfo{person}{Tetsuya Sakai}} (Eds.).
  \bibinfo{publisher}{{ACM}}, \bibinfo{pages}{11--20}.
\newblock
\href{https://doi.org/10.1145/3404835.3462875}{doi:\nolinkurl{10.1145/3404835.3462875}}


\bibitem[Zhang et~al\mbox{.}(2023b)]%
        {zhang2023mitigating}
\bibfield{author}{\bibinfo{person}{Yifei Zhang}, \bibinfo{person}{Hao Zhu},
  \bibinfo{person}{Yankai Chen}, \bibinfo{person}{Zixing Song},
  \bibinfo{person}{Piotr Koniusz}, {and} \bibinfo{person}{Irwin King}.}
  \bibinfo{year}{2023}\natexlab{b}.
\newblock \showarticletitle{Mitigating the Popularity Bias of Graph
  Collaborative Filtering: {A} Dimensional Collapse Perspective}. In
  \bibinfo{booktitle}{\emph{Advances in Neural Information Processing Systems
  36: Annual Conference on Neural Information Processing Systems 2023, NeurIPS
  2023, New Orleans, LA, USA, December 10 - 16, 2023}},
  \bibfield{editor}{\bibinfo{person}{Alice Oh}, \bibinfo{person}{Tristan
  Naumann}, \bibinfo{person}{Amir Globerson}, \bibinfo{person}{Kate Saenko},
  \bibinfo{person}{Moritz Hardt}, {and} \bibinfo{person}{Sergey Levine}}
  (Eds.).
\newblock
\urldef\tempurl%
\url{http://papers.nips.cc/paper\_files/paper/2023/hash/d5753be6f71fbfefaf47aa27ec41279c-Abstract-Conference.html}
\showURL{%
\tempurl}


\bibitem[Zhao et~al\mbox{.}(2026)]%
        {zhao2026simgr}
\bibfield{author}{\bibinfo{person}{Yuanbo Zhao}, \bibinfo{person}{Ruochen Liu},
  \bibinfo{person}{Senzhang Wang}, \bibinfo{person}{Jun Yin},
  \bibinfo{person}{Yuxin Dong}, \bibinfo{person}{Huan Gong},
  \bibinfo{person}{Hao Chen}, \bibinfo{person}{Shirui Pan}, {and}
  \bibinfo{person}{Chengqi Zhang}.} \bibinfo{year}{2026}\natexlab{}.
\newblock \bibinfo{title}{From Token Generation to Item Ranking: Direct
  Generative Recommendation with Semantic IDs}.
\newblock
\showeprint[arxiv]{2602.07847}~[cs.IR]
\urldef\tempurl%
\url{https://arxiv.org/abs/2602.07847}
\showURL{%
\tempurl}


\bibitem[Zhu et~al\mbox{.}(2021)]%
        {zhu2021popularity}
\bibfield{author}{\bibinfo{person}{Ziwei Zhu}, \bibinfo{person}{Yun He},
  \bibinfo{person}{Xing Zhao}, {and} \bibinfo{person}{James Caverlee}.}
  \bibinfo{year}{2021}\natexlab{}.
\newblock \showarticletitle{Popularity Bias in Dynamic Recommendation}. In
  \bibinfo{booktitle}{\emph{{KDD} '21: The 27th {ACM} {SIGKDD} Conference on
  Knowledge Discovery and Data Mining, Virtual Event, Singapore, August 14-18,
  2021}}, \bibfield{editor}{\bibinfo{person}{Feida Zhu},
  \bibinfo{person}{Beng~Chin Ooi}, {and} \bibinfo{person}{Chunyan Miao}}
  (Eds.). \bibinfo{publisher}{{ACM}}, \bibinfo{pages}{2439--2449}.
\newblock
\href{https://doi.org/10.1145/3447548.3467376}{doi:\nolinkurl{10.1145/3447548.3467376}}


\end{thebibliography}

\clearpage
\appendix
\section{Statistical Properties of EMA Popularity Estimation}
\label{app:theoretical-proofs:ema-estimation}
We now formalize the statistical properties of the EMA popularity estimator introduced in \cref{sec:pat}. Recall from \eqnref{eq:pat-ideal-objective} that the estimation target at each codebook level $l \in \{1, \ldots, L\}$ is the global semantic token popularity distribution $p_l = (p_{l,1}, \ldots, p_{l,M})$ under the mean-normalized item popularity weights $\{\overline{\mathrm{pop}}_i\}_{i\in\mathcal{I}}$, which satisfy $\sum_{i\in\mathcal{I}} \overline{\mathrm{pop}}_i = |\mathcal{I}|$ and $\sum_{k=1}^M p_{l,k} = 1$.

\begin{restatable}{lemma}{RestatablePATWeightedEMA} \label{lemma:pat-weighted-ema}
    \upshape
    {(\textit{Asymptotic Unbiasedness and Variance Reduction of EMA Popularity Estimation}).}
    Fix the semantic token assignments $\{s_i^{(l)}\}_{i\in\mathcal{I}}$ and mean-normalized item popularity weights $\{\overline{\mathrm{pop}}_i\}_{i\in\mathcal{I}}$ with $\sum_{i\in\mathcal{I}} \overline{\mathrm{pop}}_i = |\mathcal{I}|$, and let $p_{l,k} = \frac{1}{|\mathcal{I}|} \sum_{i\in\mathcal{I}} \overline{\mathrm{pop}}_i \, \mathbf{1}[s_i^{(l)} = k]$ be the global popularity of semantic token $k$ at level $l$. Suppose at each step $t \ge 0$, a mini-batch $B_t$ of constant size $b = |B_t|$ is sampled independently and uniformly with replacement from $\mathcal{I}$, yielding a constant decay rate $\rho_t \equiv \rho = 2^{-b/|\mathcal{I}|} \in (0, 1)$. Then the EMA estimator $E_{l,k}^{(t)}$ in \eqnref{eq:pat-ema} satisfies:
    \begin{equation} \label{eq:pat-ema-properties}
        \lim_{t\to\infty} \mathbb{E}\!\left[E_{l,k}^{(t)}\right] = p_{l,k},
        \qquad
        \lim_{t\to\infty} \operatorname{Var}\!\left(E_{l,k}^{(t)}\right) = \frac{1 - \rho}{1 + \rho} \frac{v_{l,k}}{b},
    \end{equation}
    where $v_{l,k} = \frac{1}{|\mathcal{I}|}\sum_{i\in\mathcal{I}} \big(\overline{\mathrm{pop}}_i \, \mathbf{1}[s_i^{(l)} = k] - p_{l,k}\big)^2$ is the popularity variance of semantic token $k$ at level $l$.
\end{restatable}

\begin{proof}
Since each mini-batch $B_s$ consists of $b$ items drawn independently and uniformly with replacement from $\mathcal{I}$, the random variables $X_{i,l,k} = \overline{\mathrm{pop}}_i \, \mathbf{1}[s_i^{(l)} = k]$ for $i \in B_s$ are independent and identically distributed with mean $\mathbb{E}[X_{i,l,k}] = \frac{1}{|\mathcal{I}|}\sum_{j\in\mathcal{I}} \overline{\mathrm{pop}}_j \, \mathbf{1}[s_j^{(l)} = k] = p_{l,k}$ and variance $\operatorname{Var}(X_{i,l,k}) = v_{l,k}$. Consequently, the batch estimator $\hat{E}_{l,k}^{(B_s)} = \frac{1}{b}\sum_{i\in B_s} X_{i,l,k}$ in \eqnref{eq:pat-ema} is unbiased with mean $\mathbb{E}[\hat{E}_{l,k}^{(B_s)}] = p_{l,k}$ and variance $\operatorname{Var}(\hat{E}_{l,k}^{(B_s)}) = v_{l,k} / b$.

Unrolling the linear EMA recursion $E_{l,k}^{(t)} = \rho E_{l,k}^{(t-1)} + (1-\rho)\hat{E}_{l,k}^{(B_{t-1})}$ in \eqnref{eq:pat-ema} back to $t=0$ yields:
\begin{equation} \label{eq:pat-ema-expansion}
    E_{l,k}^{(t)} = \rho^t E_{l,k}^{(0)} + (1 - \rho) \sum_{s=0}^{t-1} \rho^{t-1-s} \hat{E}_{l,k}^{(B_s)}.
\end{equation}
By the linearity of expectation and the geometric series identity $\sum_{s=0}^{t-1} \rho^{t-1-s} = \frac{1 - \rho^t}{1 - \rho}$, taking the expectation of \eqnref{eq:pat-ema-expansion} gives:
\begin{equation*}
    \mathbb{E}\!\left[E_{l,k}^{(t)}\right] = \rho^t E_{l,k}^{(0)} + (1 - \rho) p_{l,k} \sum_{s=0}^{t-1} \rho^{t-1-s} = \rho^t E_{l,k}^{(0)} + (1 - \rho^t) p_{l,k}.
\end{equation*}
Similarly, because the mini-batches $\{B_s\}_{s=0}^{t-1}$ are mutually independent across steps $s$ and $E_{l,k}^{(0)} = 1/M$ is deterministic, the variance of \eqnref{eq:pat-ema-expansion} decomposes as:
\begin{equation*}
\begin{aligned}
    \operatorname{Var}\!\left(E_{l,k}^{(t)}\right) 
    &= (1 - \rho)^2 \sum_{s=0}^{t-1} \rho^{2(t-1-s)} \operatorname{Var}\!\left(\hat{E}_{l,k}^{(B_s)}\right) \\
    &= (1 - \rho)^2 \frac{v_{l,k}}{b} \frac{1 - \rho^{2t}}{1 - \rho^2} 
     = \frac{1 - \rho}{1 + \rho} \frac{v_{l,k}}{b} (1 - \rho^{2t}).
\end{aligned}
\end{equation*}
As $t \to \infty$, both $\rho^t$ and $\rho^{2t}$ vanish, establishing the asymptotic unbiasedness and limiting variance in \eqnref{eq:pat-ema-properties}. Furthermore, since $\sum_{k=1}^M E_{l,k}^{(0)} = 1$ and $\sum_{k=1}^M p_{l,k} = 1$, the expected total mass satisfies $\sum_{k=1}^M \mathbb{E}[E_{l,k}^{(t)}] = 1$ for all $t \ge 0$. Finally, because $\frac{1-\rho}{1+\rho} < 1$ for $\rho \in (0, 1)$, $E_{l,k}^{(t)}$ strictly reduces sampling variance compared to $\hat{E}_{l,k}^{(B_t)}$ whenever $v_{l,k}>0$.
\end{proof}

\begin{figure}[t]
    \centering
    \includegraphics[width=\columnwidth]{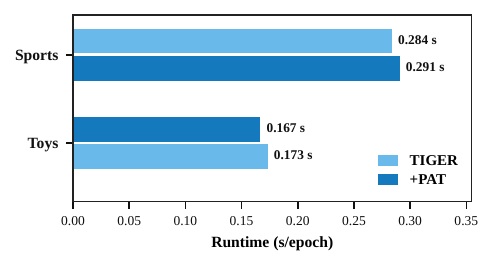}
    \caption{
        Runtime comparison (seconds per epoch) between the standard TIGER backbone and +\PAT{}. The results demonstrate that the proposed regularizations introduce only a negligible training overhead.
    }
    \Description{Runtime comparison.}
    \label{fig:runtime-comparison}
\end{figure}

\section{Supplementary Experimental Details}
\label{app:experimental-supplementary}

\subsection{Recommendation Backbones}
\label{app:backbone-details}
We evaluate each method on two representative GR backbones, namely \textbf{TIGER}~\cite{NEURIPS2023_20dcab0f} (2023) and \textbf{LETTER}~\cite{wang2024letter} (2024). The detailed configurations of the two backbones are provided below:

\noindentparnoline{TIGER~\cite{NEURIPS2023_20dcab0f}.}
TIGER is a generative recommendation framework that quantizes item textual descriptions into hierarchical semantic tokens via an RQ-VAE and predicts the next item using an encoder--decoder Transformer.  We encode each item's textual metadata into a $768$-dimensional content vector using Sentence-T5-base~\cite{ni2022sentence} model. Following~\cite{NEURIPS2023_20dcab0f}, an MLP encoder--decoder projects the vector into a $32$-dimensional latent space, where each codebook maintains $M = 256$ codewords initialized via K-means clustering and the commitment weight is set to $\beta = 0.25$. To maintain a unified $4$-token format across backbones, we use $L = 4$ residual quantization levels without appending an extra collision-resolution token. For the downstream recommender, we follow the architecture in~\cite{NEURIPS2023_20dcab0f} and adopt a T5-style Transformer encoder--decoder~\cite{raffel2020exploring} comprising $4$ encoder layers and $4$ decoder layers, with an input dimension of $128$, a feed-forward dimension of $1024$, $6$ attention heads of dimension $64$, and a dropout rate of $0.1$.

\noindentparnoline{LETTER~\cite{wang2024letter}.}
LETTER is a learnable tokenizer for generative recommendation that integrates collaborative filtering signals into RQ-VAE, which we instantiate on the TIGER framework as our second backbone. Specifically, LETTER introduces a contrastive collaborative alignment module to align quantized representations with collaborative embeddings, alongside a diversity regularization term that promotes code embedding diversity to alleviate code assignment bias. Following~\cite{wang2024letter}, we use $L = 4$ quantization levels with codebook size $M = 256$ and commitment weight $0.25$. In our implementation, we extract $256$-dimensional collaborative item embeddings from a pre-trained SASRec~\cite{kang2018sasrec} model and correspondingly set the RQ-VAE latent dimension to $d = 256$ for alignment. Collaborative alignment weight is fixed at $0.02$ and  diversity regularization weight is tuned within $\{10^{-2},10^{-3},10^{-4},10^{-5}\}$. For a fair comparison, LETTER shares the exact same downstream Transformer encoder--decoder configuration as TIGER.

\noindentparnoline{Training and Inference Details.}
For all evaluated methods, we adopt the standard leave-one-out evaluation protocol and truncate user interaction histories to the most recent $20$ items. The two-stage training and inference pipeline is configured based on the original papers as follows:
(1) \emph{Tokenizer Training:} Following the standard training setup in LETTER~\cite{wang2024letter}, we optimize the RQ-VAE tokenizer over the item catalog for $20,000$ epochs using the AdamW optimizer~\cite{loshchilov2017decoupled} with a learning rate of $10^{-3}$ and a batch size of $1,024$. For \PAT{}, we cap training interaction counts at the 99.5th percentile of positive counts, then normalize their square roots to mean one.
(2) \emph{Model Training and Inference:} We train the recommendation model by minimizing the negative log-likelihood in Eq.~\eqref{eq:gr-loss} using the AdamW optimizer with a batch size of $256$~\cite{NEURIPS2023_20dcab0f} for up to $200$ epochs, selecting the best checkpoint based on validation NDCG@5. Building upon the hyperparameter settings in~\cite{wang2024letter}, we tune the learning rate within $\{5\times 10^{-4}, 10^{-3}, 1.5\times 10^{-3}\}$ and the weight decay within $[0.02, 0.25]$. During inference, we employ prefix-tree (Trie) constrained beam search~\cite{wang2024letter} with a beam width of $B = 10$ to guarantee valid item SID generation and retrieve Top-$K$ ($K \in \{5, 10\}$) recommendations.

\subsection{Compared Methods}
\label{app:experimental-supplementary:compared-methods}
We summarize each compared baseline and its key hyperparameter configurations below:

\begin{itemize}[topsep=3pt,leftmargin=10pt,itemsep=2pt]
    \item \textbf{CRAB}~\cite{crab2026}: A codebook-rebalancing method that splits popular tokens and redistributes their child tokens via popularity-regularized K-means, coupled with a hierarchical semantic alignment loss to preserve representation consistency during generation. Key hyperparameters: token splitting ratio $10\%$, maximum split factor $M_{\mathrm{split}} \le 3$, alignment weight $\gamma = 0.2$.
    \item \textbf{GHOST}~\cite{yin2026echoesfilterbubblediagnosing}: A popularity-debiasing generative framework that combines skeleton-founded tokenization (SKT), which extends head-item SIDs to represent tail items, with asymmetric unlikelihood optimization (AUO) to penalize undesired head-item predictions for tail targets. Key hyperparameters: head item ratio $= 20\%$, head SID length $L_h \in \{3, 4, 5\}$, tail extension length $L_t \in \{1, 2, 3\}$, AUO candidate sizes $K_a = 200, K_b = 5$, AUO weight $\alpha \in \{0.01, 0.05, 0.1, 0.2, 0.3, 0.5\}$.
    \item \textbf{TWMTL}~\cite{tokenweighted2026}: A multi-target curriculum learning method that integrates front-greater position weighting and effective-number token frequency weighting into the cross-entropy training objective. Key hyperparameters: effective-number coefficient $\beta = 0.99$, curriculum transition rate $c \in 
    \{10^{-5}, 3\times 10^{-5}, 5\times 10^{-5}\}$.
    \item \textbf{CARE}~\cite{care2026}: A reasoning-enhanced generative recommendation method that incorporates query-anchored reasoning and progressive history encoding across token-generation stages, regularized by a query-diversity loss to prevent redundant reasoning. Key hyperparameters: diversity weight $\alpha \in \{0.1, 0.3, 0.5, 0.7, 1.0\}$, stage-wise query allocation $= (1, 1, 4, 4)$.
    \item \textbf{LogDet}~\cite{zhang2023mitigating}: A representation decorrelation method that applies log-determinant divergence regularization to embedding covariance matrices to mitigate dimensional collapse and alleviate popularity bias. Key hyperparameters: decorrelation weight $\lambda \in \{10^{-4}, 10^{-3}, 10^{-2}, 10^{-1}\}$.
    \item \textbf{ReSN}~\cite{lin2025recommendation}: A spectral regularization method that constrains  the largest singular value of the predicted interaction matrix to mitigate popularity bias. Key hyperparameters: spectral regularization weight $\beta \in \{10^{-3}, 10^{-4}, 10^{-5}, 10^{-6}\}$.
    \item \textbf{SPRINT}~\cite{SPRINT2026}: A layer-wise spectral regularization framework that jointly constrains the spectral properties of attention aggregation and feed-forward transformations to suppress popularity bias amplification in deep sequential recommenders. Key hyperparameters: attention weight $\lambda_{\mathrm{attn}} \in \{2.5, 5.0, 7.5, 10.0\}$, feed-forward weight $\lambda_{\mathrm{ffn}} \in \{10^{-4}, 10^{-3}, 10^{-2}, 10^{-1}\}$.
    \item \textbf{\PAT{} (Ours)}: The proposed popularity-aware tokenization method that regularizes the RQ-VAE tokenizer to mitigate popularity bias at the tokenization source. Key hyperparameters: regularization weight $\lambda \in \{10^{-7}, 10^{-6}, 10^{-5}, 10^{-4}\}$, temperature $\tau \in \{0.5, 1.0, 1.5, 2.0\}$.
\end{itemize}

\end{document}